\documentclass[aps,prl,reprint,superscriptaddress,floatfix,nobibnotes,longbibliography]{revtex4-2}
\usepackage[T1]{fontenc}
\usepackage{fix-cm}
\usepackage{mathtools,amssymb,amsthm}
\mathtoolsset{showonlyrefs}
\usepackage{graphicx}
\usepackage{times}
\usepackage{xcolor}
\usepackage{tikz}
\usepackage[colorlinks=true,citecolor=teal,linkcolor=teal,urlcolor=teal]{hyperref}

\newcommand{\code}[1]{[\![#1]\!]}

\newtheorem{observation}{Observation}
\newtheorem{theorem}{Theorem}
\newtheorem{lemma}{Lemma}

\makeatletter
\@booleantrue\acknowledgments@sw
\makeatother

\begin{document}

\title{Trading magic for measurements in quantum error correction}

\makeatletter
\DeclareRobustCommand{\equalcontrib}{\frontmatter@footnote{These authors contributed equally to this work.}}
\makeatother
\author{Zhenhuan Liu\equalcontrib}
\email{qubithuan@gmail.com}
\affiliation{Quantum Research Center, Technology Innovation Institute (TII), Abu Dhabi, United Arab Emirates}

\author{Boren Gu\equalcontrib}
\email{b.gu@fu-berlin.de}
\affiliation{Dahlem Center for Complex Quantum Systems, Freie Universit\"at Berlin, 14195 Berlin, Germany}

\author{Zi-Wen Liu}
\email{zwliu0@tsinghua.edu.cn}
\affiliation{Yau Mathematical Sciences Center, Tsinghua University, 100084 Beijing, China}

\begin{abstract}
Quantum error correction relies on measurements to extract error syndromes, yet they can incur substantial noise and latency on realistic physical platforms.
We show that magic gates can reduce the number of measurements by enabling coherent evaluation of nonlinear correction rules, but a fundamental tradeoff limits how many measurements a given amount of magic can replace.
For any $\code{n,k,d}$ stabilizer code, exact recovery at the full correction radius requires $M+T=\Omega(d)$, where $M$ and $T$ denote the worst-case counts of binary Pauli measurements and elementary magic gates, respectively.
This bound holds even when the two types of operations are interleaved adaptively.
A stronger $\Omega(d+k)$ lower bound applies to $T$ alone when few measurements are used and to $M+T$ at any measurement budget when both resources have constant effective weight.
Motivated by this tradeoff, we define the \emph{recovery complexity} of a stabilizer code as the minimum of $M+T$ over all exact decoders.
For constant-rate codes with $d\geq5$, the parameters $n$, $k$, and $d$ fully determine how the recovery complexity scales.
At vanishing rate, however, we construct different families of codes sharing the parameters $\code{d^2,1,d}$ in which varying the code structure alone yields every scaling from $\Theta(d)$ to $\Theta(d\log d)$.
These results connect the resource theory of magic to quantum error correction by quantifying the cost of replacing classical feedback with coherent control.
\end{abstract}

\maketitle
\setcounter{secnumdepth}{1}

\section{Introduction}

Quantum error correction (QEC) is central to making noisy quantum processors reliable enough to solve problems beyond the reach of classical computers~\cite{Campbell2017,EisertPreskill2025}.
Stabilizer codes provide a standard practical framework for QEC~\cite{Gottesman1997,Terhal2015,Roffe2019,Gu2026,BhardwajMaMeister2026}, in which an $\code{n,k,d}$ code encodes $k$ logical qubits in the common $+1$ eigenspace of a set of commuting Pauli checks on $n$ physical qubits.
The distance $d$ guarantees exact recovery from arbitrary errors affecting up to $t=\lfloor(d-1)/2\rfloor$ physical qubits.
Because physical errors accumulate during both storage and computation, protecting the encoded state typically involves repeated rounds of recovery~\cite{StilckFranca2021,Mele2026}.
In the conventional approach, each round uses Clifford gates to couple ancillas to the data and Pauli measurements to read out the checks.
The resulting \emph{error syndrome} identifies the violated checks without revealing the logical state, and a classical decoder uses it to select a correction~\cite{GoogleQAI2025}.

Relying on mid-circuit measurement and feedback, however, can be costly in practice.
Even on platforms with high-fidelity gates~\cite{Smith2025,Evered2023,Ransford2026}, readout errors can corrupt the syndrome and feedback latency can delay subsequent operations~\cite{GoogleQAI2025,Hothem2025}.
For example, in neutral-atom arrays, fluorescence readout can take much longer than an entangling gate~\cite{Bluvstein2026}, although cavity-enhanced detection can substantially shorten this delay~\cite{Lee2026Readout}.

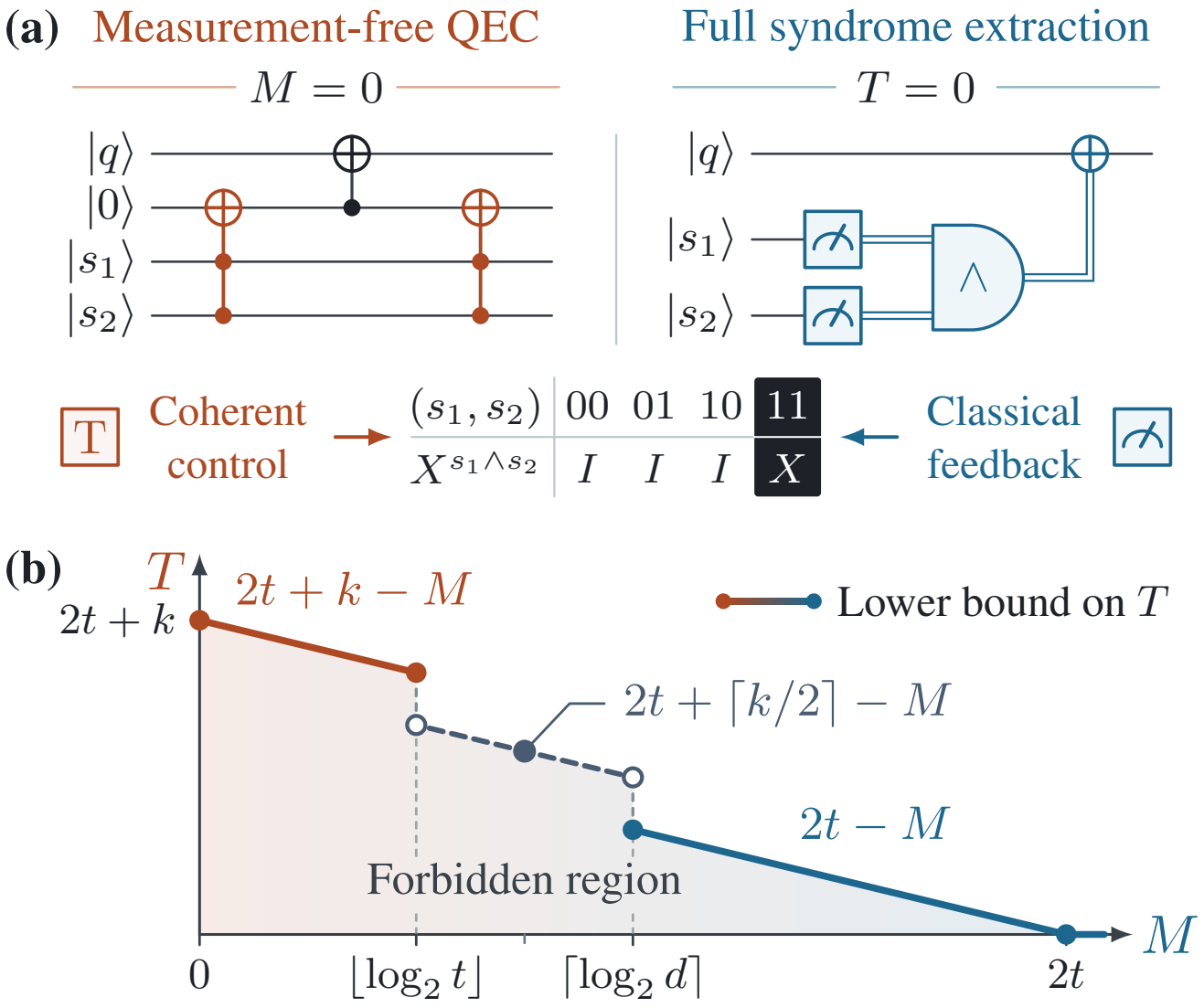
\begin{figure}[htbp]
\centering
\resizebox{\columnwidth}{!}{%
\begingroup
\definecolor{ink}{HTML}{1E2228}%
\definecolor{wire}{HTML}{394048}%
\definecolor{blueq}{HTML}{1D678F}%
\definecolor{copper}{HTML}{AD4923}%
\definecolor{softblue}{HTML}{EFF6FA}%
\definecolor{lightline}{HTML}{BCC8CE}%
\newcommand{\figOnesz}[1]{\fontsize{#1}{11}\selectfont}%
\newcommand{\figOneketq}[1]{\lvert #1\rangle}%
\newcommand{\figOnemeter}[2]{%
 \begin{scope}[shift={(#1,#2)},color=blueq,line width=.7pt]
  \draw[fill=softblue] (-5.9,-5.9) rectangle (5.9,5.9);
  \draw (-3.96,-2) arc[start angle=180,end angle=0,x radius=3.96pt,y radius=3.26pt];
  \draw[line width=.82pt] (-.35,-1.98)--(2.38,2.95);
 \end{scope}}%
\newcommand{\figOnetarget}[3]{%
 \begin{scope}[shift={(#1,#2)},line width=.7pt,color=#3]
   \draw[fill=white] (0,0) circle[radius=3.65pt];
   \draw (-3.65,0)--(3.65,0) (0,-3.65)--(0,3.65);
 \end{scope}}%
\newcommand{\figOnecontrol}[3]{\fill[#3] (#1,#2) circle[radius=1.8pt];}%
\tikzset{std/.style={x=1pt,y=1pt,line width=.53pt,line cap=round,line join=round,
  inner sep=0pt,outer sep=0pt,color=ink,font=\figOnesz{9.6}},
  figOnePin/.style={anchor=east,font=\figOnesz{9.3}},
  thinwire/.style={draw=wire,line width=.5pt},
  classic/.style={double=white,double distance=.95pt,draw=blueq,line width=.44pt,line cap=butt,line join=miter}}%
\definecolor{midq}{HTML}{485B70}%
\begin{tikzpicture}[std]
\node[anchor=west,font=\figOnesz{10}] at (-7,204) {\textbf{(a)}};
\node[anchor=west,font=\figOnesz{10}] at (-7,90.4) {\textbf{(b)}};
\begin{scope}[yshift=53pt]
\begin{scope}[yshift=31pt]
\node[text=blueq,font=\figOnesz{9.8}] at (184.5,120) {Full syndrome extraction};
\node[text=copper,font=\figOnesz{9.8}] at (58.5,120) {Measurement-free QEC};
\foreach \x/\c/\m in {184.5/blueq/T,58.5/copper/M}{
  \draw[\c!48,line width=.48pt] (\x-51,108)--(\x-17,108) (\x+17,108)--(\x+51,108);
  \node[text=ink,font=\figOnesz{9.5}] at (\x,108) {$\m=0$};
}
\draw[lightline,line width=.44pt] (121.5,54)--(121.5,98);
\begin{scope}[xshift=126pt]
\foreach \y/\s in {94/q,76/s_1,60/s_2}{
  \node[figOnePin] at (21,\y) {$\figOneketq{\s}$};
}
\draw[thinwire] (24,94)--(108,94) (24,76)--(41,76) (24,60)--(41,60);
\draw[classic] (41,76)--(63,76);
\draw[classic] (41,60)--(63,60);
\figOnemeter{41}{76}
\figOnemeter{41}{60}
\draw[classic] (78,68)--(95,68)--(95,94);
\draw[draw=blueq,fill=softblue,line width=.65pt] (62,57)--(70,57)
  arc[start angle=-90,end angle=90,radius=11pt]--(62,79)--cycle;
\node[text=blueq,font=\figOnesz{10}] at (70.5,68) {$\wedge$};
\figOnetarget{95}{94}{blueq}
\end{scope}
\begin{scope}[xshift=-126pt]
\foreach \y/\s in {94/q,82.67/0,71.33/s_1,60/s_2}{
 \node[figOnePin] at (147,\y) {$\figOneketq{\s}$};
 \draw[thinwire] (150,\y)--(234,\y);
}
\foreach \x in {165,219}{
 \draw[copper,line width=.73pt] (\x,60)--(\x,82.67);
 \figOnecontrol{\x}{60}{copper}\figOnecontrol{\x}{71.33}{copper}
 \figOnetarget{\x}{82.67}{copper}
}
\draw[wire,line width=.62pt] (192,82.67)--(192,94);
\figOnecontrol{192}{82.67}{ink}\figOnetarget{192}{94}{ink}
\end{scope}
\end{scope}
\figOnemeter{232}{65.5}
\draw[copper,fill=copper!6,line width=.7pt] (5.1,59.6) rectangle (16.9,71.4);
\node[text=copper,font=\figOnesz{10}] at (11,65.5) {$\mathrm{T}$};
\node[text=blueq,align=center,font=\figOnesz{9.0}] at (203,65.5) {Classical\\feedback};
\node[text=copper,align=center,font=\figOnesz{9.0}] at (40,65.5) {Coherent\\control};
\draw[copper,line width=.75pt,-latex] (62.5,65.5)--(74.5,65.5);
\draw[blueq,line width=.75pt,-latex] (180.5,65.5)--(168.5,65.5);
\begin{scope}[font=\figOnesz{8.7},every node/.style={anchor=base}]
 \fill[ink,rounded corners=.8pt] (150.5,53) rectangle (164.5,78);
 \draw[lightline,line width=.42pt] (78.5,65.5)--(150.5,65.5) (108.5,53)--(108.5,78);
 \draw[white,line width=.38pt] (150.5,65.5)--(164.5,65.5);
 \node at (92,69.3) {$(s_1,s_2)$};
 \node at (92,55.75) {$X^{s_1\land s_2}$};
 \foreach \x/\v in {115.5/00,129.5/01,143.5/10}{
   \node at (\x,69.3) {$\v$};
   \node at (\x,55.9) {$I$};
 }
 \node[text=white] at (157.5,69.3) {$11$};
 \node[text=white] at (157.5,55.9) {$X$};
\end{scope}
\end{scope}
\begin{scope}[shift={(34,14)}]
  \path[shade,left color=copper!11,middle color=midq!8,right color=blueq!12]
    (0,0)--(0,66)--(45.5,55)--(45.5,44)--(91,33)--(91,22)--(182,0)--cycle;
  \draw[wire,line width=.58pt,-latex] (0,0)--(0,80);
  \draw[wire,line width=.58pt,-latex] (0,0)--(196,0);
  \node[anchor=east,text=ink,font=\figOnesz{9.1}] at (-4.9,66) {$2t+k$};
  \node[text=copper,font=\figOnesz{11.4}] at (-7,76.4) {$T$};
  \node[text=blueq,font=\figOnesz{11.4}] at (203.8,0) {$M$};
  \draw[midq!83,line width=.5pt] (68.25,0)--(68.25,-1.8);
  \draw[wire!48,dash pattern=on 1.3pt off 1.6pt] (45.5,0)--(45.5,5) (45.5,16.5)--(45.5,44) (91,0)--(91,5) (91,16.5)--(91,22);
  \draw[midq!69,line width=.65pt,dash pattern=on 1.45pt off 1.6pt] (45.5,44)--(45.5,55) (91,22)--(91,33);
  \foreach \x/\v in {0/0,45.5/{\lfloor\log_2 t\rfloor},91/{\lceil\log_2 d\rceil},182/{2t}}{
    \draw[wire] (\x,0)--(\x,-2.2);
    \node[anchor=base,font=\figOnesz{9.1}] at (\x,-11.3) {$\v$};
  }
  \draw[midq,line width=1.12pt,dash pattern=on 2.95pt off 1.84pt,dash phase=1.95pt] (45.5,44)--(91,33);
  \foreach \x/\y in {45.5/44,91/33}{\draw[midq,fill=white,line width=.82pt] (\x,\y) circle (1.91pt);}
  \draw[copper,line width=1.45pt] (0,66)--(45.5,55);
  \draw[blueq,line width=1.45pt] (91,22)--(182,0)--(190,0);
  \foreach \x/\y in {0/66,45.5/55}{\fill[copper] (\x,\y) circle (2.15pt);}
  \foreach \x/\y in {91/22,182/0}{\fill[blueq] (\x,\y) circle (2.15pt);}
  \draw[midq,line width=.54pt] (68.25,38.5)--(77.7,48.5)--(85,48.5);
  \fill[midq] (68.25,38.5) circle (2.4pt);
  \node[text=copper,font=\figOnesz{9.9}] at (32.5,72.3) {$2t+k-M$};
  \node[anchor=west,text=midq,font=\figOnesz{9.9}] at (89,48.5) {$2t+\lceil k/2\rceil-M$};
  \node[text=blueq,font=\figOnesz{9.9}] at (142,23) {$2t-M$};
  \node[text=wire,font=\figOnesz{9.6}] at (68.25,10.75) {Forbidden region};
  \shade[left color=copper,middle color=midq,right color=blueq] (110,69.3) rectangle (129,70.7);
  \fill[copper] (110,70) circle (1.65pt);
  \fill[blueq] (129,70) circle (1.65pt);
  \node[anchor=west,text=ink,font=\figOnesz{9.2}] at (134,70) {Lower bound on $T$};
\end{scope}
\end{tikzpicture}%
\endgroup%
}
\caption{\textbf{Trading magic for measurements in QEC.}
(a) Both circuits implement the same nonlinear correction $X^{s_1\land s_2}$, flipping the data qubit only for syndrome $11$.
Full syndrome extraction ($T=0$, right) uses classical feedback, while measurement-free QEC ($M=0$, left) uses magic gates for coherent control.
(b) $M$ and $T$ count binary Pauli measurements and magic gates in the worst case.
The code stores $k$ logical qubits and corrects up to $t=\lfloor(d-1)/2\rfloor$ errors.
The curve shows the lower bound on $T$ for each measurement budget $M$, as described in Theorem~\ref{thm:tradeoff}.
For any $(M,T)$ in the shaded forbidden region below the curve, no exact decoder can meet both budgets.}
\label{fig:overview}
\end{figure}

Measurement-free and autonomous QEC can eliminate syndrome readout by moving decoding and feedback into the quantum device.
Measurement-free circuits store the syndrome in quantum ancillas and use it to control the correction coherently~\cite{Crow2016,Ercan2018,Heussen2024,Butt2026}.
Conditioning a correction on several syndrome bits can require operations beyond the Clifford group~\cite{Nelson2026Memory,Kadlec2026}, often realised by gates with multiple quantum controls~\cite{Ercan2018,Perlin2023,Heussen2024}, as illustrated in Fig.~\ref{fig:overview}(a).
Autonomous QEC instead builds the correction into the dynamics of an open quantum system~\cite{Kapit2016,Gertler2021}, which typically relies on carefully engineered dissipation.
Both approaches reduce the need for readout and classical feedback by placing new demands on the quantum hardware.
This raises a natural question.
Can more efficient recovery protocols use fewer syndrome measurements without increasing the demand for other resources, or is some additional cost unavoidable?

In this work, we show that a sufficiently small measurement budget makes quantum magic indispensable for exact recovery.
Magic refers to resources beyond the stabilizer formalism that are essential for universal quantum computation~\cite{BravyiKitaev2005,Campbell2017,Veitch2014Magic,LiuWinter2022,BravyiHaah2012Distillation,Gidney2024Cultivation,Rosenfeld2026Cultivation,Omanakuttan2026MagicGates,Gu2026InPlace}.
The key observation is that recovery involves nonlinear decisions, such as the majority vote in the repetition code.
By measuring the syndrome, the decoder can delegate the required nonlinear Boolean computation to a classical processor.
Making the same decision coherently requires magic because Clifford gates alone can deterministically compute only affine Boolean functions.
As summarised in Fig.~\ref{fig:overview}(b), exact recovery at the full correction radius requires $M+T=\Omega(d)$ for every stabilizer code.
When few measurements are used, the magic cost alone satisfies $T=\Omega(d+k)$.
The magic cost therefore grows with the two defining capabilities of a quantum code---its ability to correct errors and its capacity to store quantum information.

Motivated by this tradeoff, we define the \emph{recovery complexity} of a stabilizer code as the minimum of $M+T$ over all exact decoders, which is an intrinsic property of the code.
For constant-rate codes with $d\geq5$, including high-rate quantum low-density parity-check families~\cite{BreuckmannEberhardt2021, TillichZemor2014,PanteleevKalachev2022}, the code parameters alone fix its scaling at $\Theta(d\log_2(2+n/d))$.
At vanishing rate, however, the structure of the code affects the asymptotic scaling: even for given parameters $\code{d^2,1,d}$, we construct families spanning the entire range from $\Theta(d)$ to $\Theta(d\log d)$.
Finally, to account for fault propagation, we also restrict the effective weight of each measurement and magic gate, defined as the number of input qubits it probes.
When both weights are bounded by constants, the linear dependence on $k$ persists for every measurement budget, giving $M+T=\Omega(d+k)$. The geometry of logical operators can impose an even stronger constraint. For rotated surface codes of odd distance, despite having $k=1$, the minimum of $M+T$ rises from $\Theta(\sqrt n)$ to $\Theta(n)$.

\section{The measurement--magic tradeoff}
\label{sec:distance}

Our main result rests on two simple observations, with proofs given in Appendix~\ref{app:decisions}.
First, Clifford unitaries can compute only affine Boolean functions, that is, linear functions over $\mathbb F_2$ up to a constant.
Second, for any stabilizer code with $d\ge3$, exact recovery at the full correction radius requires processing two independent nonlinear functions of the syndrome per logical qubit.

\begin{observation}
\label{obs:affine}
A Clifford unitary computes a Boolean function $f$ exactly if, for every computational-basis input $|x\rangle$ with a fixed ancilla state, it leaves a designated output qubit in $|f(x)\rangle$.
Every such function has the affine form $f(x)=c\oplus\bigoplus_{i\in S}x_i$ for a given bit $c$ and subset $S$ of input positions.
\end{observation}

The three-qubit repetition code illustrates why this restriction matters for recovery.
With at most one bit flip, two CNOTs suffice to record whether the first qubit disagrees with the second and third, giving syndrome bits $s_1$ and $s_2$.
The first qubit needs a flip precisely when both comparisons indicate a mismatch. This is the nonlinear rule $s_1\land s_2$ in Fig.~\ref{fig:overview}(a).
More generally, the syndrome of a correctable error determines which logical Pauli correction to apply~\cite{KnillLaflamme1997}. We show that computing this correction necessarily involves nonlinear Boolean functions.

\begin{observation}
\label{obs:nonlinear}
For any Clifford encoding of an $\code{n,k,d}$ stabilizer code with $d\ge3$, the logical $X$ and $Z$ corrections at the full correction radius require $2k$ independent nonlinear Boolean functions of the syndrome.
Each function has algebraic degree at least $t+1=\lceil d/2\rceil$ over $\mathbb F_2$.
\end{observation}

\begin{figure}[t]
\centering
\includegraphics[width=\columnwidth]{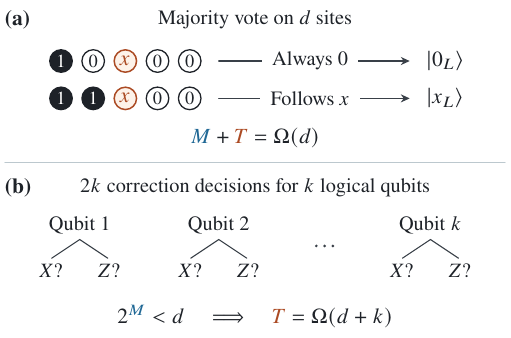}
\caption{\textbf{Measurement and magic costs in QEC} depend on (a) the degree of the nonlinear Boolean functions required for recovery and (b) the number of independent such functions.}
\label{fig:lower-bound-logic}
\end{figure}

We illustrate this observation with the five-site majority vote of Fig.~\ref{fig:lower-bound-logic}(a). The output is zero regardless of $x$ when only one other bit is flipped, but follows $x$ when two are flipped.
To see why the degree grows with $t$, fix any extension of the correction rule to all syndromes.
Choose a smallest subset of the single-qubit factors of a logical $\bar X$ that flips the recovered bit.
The full string flips it, but no subset of at most $t$ factors does.
If only the chosen $r\ge t+1$ factors can occur, the bit flips exactly when all $r$ occur.
This AND has polynomial $x_1\cdots x_r$ over $\mathbb F_2$, where $x_i$ indicates whether factor $i$ is applied.
Since the syndrome and the logical flip before correction are both linear in the $x_i$, the correction function itself must have degree at least $r$.
For independence, consider Fig.~\ref{fig:lower-bound-logic}(b). If one correction bit followed from the others and the syndrome by an affine rule, the relation would hold on the identity and all single-qubit errors. Linearity in the physical error would then extend it to every Pauli. Yet a logical Pauli can flip just that bit without changing the syndrome.
Earlier work also explored the affine restriction on Clifford computation and the need for nonlinear processing in QEC~\cite{Buhrman2006Clifford,Nelson2026Memory,Kadlec2026}.

Since Clifford unitaries alone cannot evaluate a nonlinear correction rule, a decoder must draw on one or both of the resources shown in Fig.~\ref{fig:overview}.
A classical computer can evaluate the rule from Pauli measurement outcomes and feed the result back to the circuit.
Alternatively, the circuit can evaluate the rule coherently using magic gates.
To quantify this tradeoff, we fix the code and assume that errors precede an otherwise ideal recovery circuit.
Exact recovery must correct every Pauli error of weight at most $t=\lfloor(d-1)/2\rfloor$ without postselection.
Let $M$ and $T$ count binary Pauli measurements and native $\mathrm{T}$ or $\mathrm{T}^{\dagger}$ gates, respectively, each maximized over branches possible on at least one allowed input.
We allow arbitrary adaptive interleaving of these operations.
Clifford gates, stabilizer ancillas, discard and classical processing are free.

\begin{theorem}
\label{thm:tradeoff}
For any $\code{n,k,d}$ stabilizer code with $k\ge1$ and $d\ge3$, exact recovery of every encoded state after any Pauli error of weight at most $t=\lfloor(d-1)/2\rfloor$ requires
\begin{equation}
 M+T\ \geq\ \left\{\begin{array}{@{\,}l@{\quad}l@{}}
  2t+k,                & 2^{M}\leq t,\\[2pt]
  2t+\lceil k/2\rceil, & t<2^{M}<d,\\[2pt]
  2t,                  & 2^{M}\geq d.
 \end{array}\right.
 \label{eq:unified-tradeoff}
\end{equation}
\end{theorem}

The full proof is given in Appendix~\ref{app:unified}. Theorem~\ref{thm:tradeoff}, illustrated in Fig.~\ref{fig:overview}(b), shows that exact recovery requires $M+T=\Omega(d)$ for every stabilizer code.
When the measurement budget is small ($2^M<d$), the magic cost alone satisfies $T=\Omega(d+k)$.
Once $2^M$ reaches $d$, the distance bound persists, but the additional cost proportional to $k$ is no longer universal.
For $d\geq5$, a weaker, logarithmic dependence on $k/d$ remains in the lower bound on $M+T$, as we show in Sec.~\ref{sec:complexity}.

Observation~\ref{obs:nonlinear} directly guides the intuition for the roles of $d$ and $k$ in Eq.~\eqref{eq:unified-tradeoff}. As illustrated in Fig.~\ref{fig:lower-bound-logic}, we examine both the degree of a single nonlinear correction function and the number of such independent functions. Specifically, deciding whether to apply a logical $X$ correction requires a Boolean function of degree at least $\lceil d/2\rceil$. As shown in Appendix~\ref{app:affine-tree}, $M$ measurements and $T$ magic gates can achieve degree at most $M+T+1$.
Even this one decision therefore requires $M+T=\Omega(d)$.
For $k$ logical qubits, the decoder must make $2k$ independent decisions of this kind, one for each logical $X$ and $Z$ correction.
Without measurements, the decoder must make all these decisions coherently.
Since each $\mathrm{T}$ gate can lift at most one independent affine constraint, this requires at least $2k$ magic gates.
Measurements allow the decoder to use a different correction rule on each branch.
Although restricting the set of compatible errors can make some of the $2k$ correction functions affine, each branch must still determine all $2k$ correction bits.
When $2^M<d$, we show that at least one measurement prefix retains $\Omega(k)$ independent nonlinear decisions, requiring $\Omega(k)$ magic gates.
In Appendix~\ref{app:threshold-example} we further show this measurement threshold is sharp.
For $k=d^3$, the decoder uses $M=\lceil\log_2 d\rceil$ measurements to select one of $d$ logical frames shared by all $k$ blocks, with $T=O(d^2\log d)=o(k)$ magic gates.

\section{Recovery complexity for given code parameters}
\label{sec:complexity}

The previous section establishes the fundamental tradeoff between Pauli measurements and magic gates.
For a given code, how should a decoder combine these resources to achieve exact recovery at the lowest total cost?
To quantify this limit, we define the \emph{recovery complexity} of a code $\mathcal C$ as the minimum combined cost over all exact decoders,
\begin{equation}
 \mathcal R_t(\mathcal C)=\min_{\text{exact recovery}}(M+T).
 \label{eq:recovery-complexity}
\end{equation}
Changing the stabilizer generators or the logical basis leaves this minimum unchanged, as does any local Clifford transformation or qubit permutation.
Therefore, the recovery complexity constitutes an intrinsic property of the code,
and we first show that the code parameters $\code{n,k,d}$ alone give the following bounds:

\begin{theorem}
\label{thm:rate}
For any $\code{n,k,d}$ stabilizer code with $k\geq1$ and $d\geq5$, the recovery complexity at the full correction radius satisfies
\begin{equation}
 c d\log_2\!\left(2+\tfrac{k}{d}\right)
 \leq \mathcal R_t(\mathcal C) \leq
 C d\log_2\!\left(2+\tfrac{n}{d}\right)
 \label{eq:rate-range}
\end{equation}
for universal constants $c,C>0$.
\end{theorem}

The two logarithms in Eq.~\eqref{eq:rate-range} come from counting combinations of logical sign changes for the lower bound and physical errors for the upper bound.
For the lower bound, fix a branch that can occur in the absence of errors. It defines at most $M+T$ parity tests, each of which records whether the error commutes with a given Pauli. A correctable error that passes all the tests must preserve all $2k$ logical signs in the chosen frame.
Since single-qubit Paulis generate all Pauli errors, we can choose $2k$ of them with independent effects on the $2k$ logical signs.
Set $a=\lfloor t/2\rfloor$. For $k\geq a$, consider all products of $a$ distinct members of this set. No two can have the same test string. Otherwise multiplying them together would give a correctable error that passes every test but changes a logical sign. We thus need at least $\binom{2k}{a}$ strings, or $\log_2\binom{2k}{a}$ tests, leading to the presented lower bound.

For the upper bound, two distinct correctable syndromes coincide on a uniformly random parity with probability $1/2$~\cite{Delfosse2022Beyond,Anker2025Compressing}. A collision on the entire list would leave a Pauli of weight at most $2t$ with nonzero syndrome undetected, namely the product of the two errors.
There are at most $\sum_{j=1}^{2t}3^j\binom{n}{j}$ such Paulis. Each independent parity halves the probability that a given error escapes detection. A union bound then rules out all collisions for some choice of parities once their number exceeds the logarithm of this count. The resulting $O(d\log_2(2+n/d))$ outcomes determine the syndrome and hence the correction. The detailed proof of Eq.~\eqref{eq:rate-range} is given in Appendix~\ref{app:hash-invariant}.

For constant-rate families, $k=\Theta(n)$, the two bounds coincide up to constant factors. The parameters alone then fix the scaling $\mathcal R_t(\mathcal C)=\Theta(d\log_2(2+n/d))$,
which further reduces to $\Theta(n)$ for asymptotically good quantum low-density parity-check codes with $k=\Theta(n)$ and $d=\Theta(n)$.

At vanishing rate, however, the structure of the code also shapes how recovery complexity scales.
For $\code{d^2,1,d}$ codes, the bounds in Eq.~\eqref{eq:rate-range} differ by a factor of order $\log_2 d$.
By varying the structure of the logical operators for given $n$, $k$ and $d$, we realize every scaling from $\Theta(d)$ to $\Theta(d\log_2 d)$.

\begin{theorem}
\label{thm:hierarchy}
For every function $g$ with $1\leq g(d)\leq\log_2 d$, there is a family of $\code{d^2,1,d}$ Calderbank--Shor--Steane (CSS) codes with $d_X=d_Z=d$ and
\begin{equation}
 \mathcal R_t(\mathcal C_g)=\Theta\!\left(d\,g(d)\right)
 \label{eq:hierarchy}
\end{equation}
at the full correction radius as odd $d$ tends to infinity. The same range is attainable along a common sequence of CSS parameters with $n=\Theta(d^2)$, $k=\Theta(d)$ and $d_X=d_Z=d$, independent of $g$.
\end{theorem}

The rotated surface code~\cite{Horsman2012,GoogleQAI2025} attains the lower endpoint of Eq.~\eqref{eq:hierarchy} as shown in Appendix~\ref{app:surface} and Fig.~\ref{fig:rsc-majority}.
Its $d$ disjoint rows represent the same logical $Z$. Since at most $t$ rows can change sign, comparing each row with a reference row reveals by majority vote whether the reference sign has flipped. These comparisons reveal no logical information. A second vote on the columns does the same for logical $X$.
Each vote takes $O(d)$ elementary Boolean operations, which can be split between classical feedback and coherent gates, giving $M+T=O(d)$ throughout the tradeoff.

What makes some codes with the same parameters harder to decode? Consider the two eigenstates of logical $X$. In the absence of errors, measuring any physical representative of logical $X$ perfectly distinguishes them. Under a random Pauli error of weight at most $t$, however, a representative whose sign flips nearly half the time yields almost identical outcome probabilities for the two states. Let $v$ denote the largest remaining difference in the probability of obtaining $+1$ over all representatives. Exact recovery must restore this difference to unity.
As we show in Appendix~\ref{app:visibility}, propagating the output logical $X$ backward through the decoder expresses the recovered signal as a linear combination of these weak signals. Each measurement can at most double the sum of absolute Pauli coefficients, while a $\mathrm{T}$ gate can increase it by a factor of at most $\sqrt{2}$. Consequently,
\begin{equation}
 2^{M+T/2}v\geq 1.
 \label{eq:logical-visibility}
\end{equation}
\noeqref{eq:logical-visibility}
Thus, the weaker the surviving logical signal, the more measurements and magic gates are required to restore it.

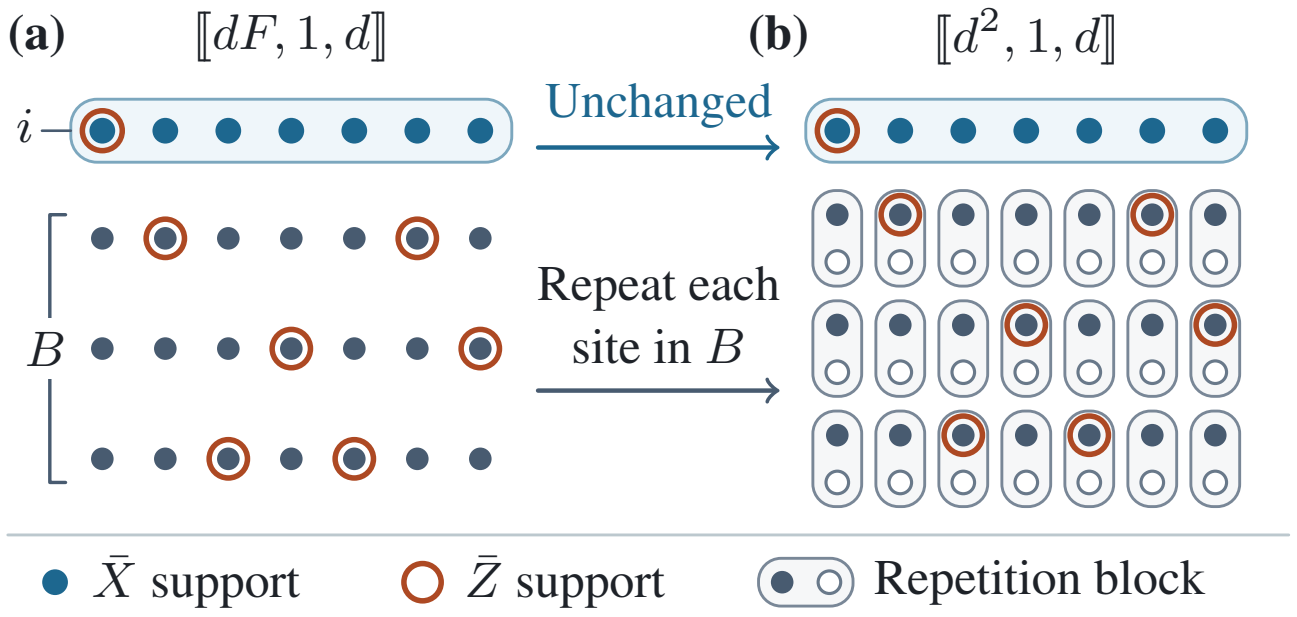
\begin{figure}[t]
\centering
\resizebox{0.98\columnwidth}{!}{%
\begingroup
\definecolor{ink}{HTML}{1E2228}%
\definecolor{wire}{HTML}{485B70}%
\definecolor{blueq}{HTML}{1D678F}%
\definecolor{copper}{HTML}{AD4923}%
\definecolor{softblue}{HTML}{EFF6FA}%
\definecolor{lightline}{HTML}{BCC8CE}%
\begin{tikzpicture}[x=1pt,y=1pt,inner sep=0pt,outer sep=0pt,
  line cap=round,line join=round,line width=.6pt,color=ink,
  font=\fontsize{9.5}{11}\selectfont,
  block/.style={rounded corners=4.3pt,draw=wire!73,fill=wire!5,line width=.55pt},
  zmark/.style={draw=copper,line width=1.05pt}]
\path[use as bounding box] (0,0) rectangle (244,114);
\node[anchor=west] at (0,108) {\textbf{(a)}};
\node at (54,108) {$\code{dF,1,d}$};
\node[anchor=west] at (141,108) {\textbf{(b)}};
\node at (194,108) {$\code{d^2,1,d}$};
\foreach \base in {18,158}{
  \filldraw[fill=softblue,draw=blueq!58,rounded corners=5pt,line width=.55pt]
    (\base-6,84) rectangle (\base+78,96);
  \foreach \j in {0,...,6}{\fill[blueq] (\base+12*\j,90) circle (2.45pt);}
  \draw[zmark] (\base,90) circle (3.8pt);
}
\node[anchor=west] at (1.6,91) {$i$};
\draw[wire,line width=.5pt] (6.5,90)--(12,90);
\draw[wire,line width=.65pt] (11,74)--(8,74)--(8,23)--(11,23);
\node[fill=white,inner ysep=2.5pt] at (7.2,48.5) {$B$};
\foreach \j in {0,...,6}{
  \foreach \u in {0,1,2}{
    \fill[wire] (18+12*\j,69.5-21*\u) circle (2.15pt);
    \draw[block] (158+12*\j-4.65,69.5-21*\u-9.1) rectangle ++(9.3,18.2);
    \fill[wire] (158+12*\j,74-21*\u) circle (2.15pt);
    \draw[wire!82,fill=white] (158+12*\j,65-21*\u) circle (2.15pt);
  }
}
\foreach \j/\u in {1/0,5/0,3/1,6/1,2/2,4/2}{
  \draw[zmark] (18+12*\j,69.5-21*\u) circle (3.65pt);
  \draw[zmark] (158+12*\j,74-21*\u) circle (3.65pt);
}
\node[text=blueq] at (124,94.8) {Unchanged};
\draw[blueq,->,line width=.85pt] (101,86.8)--(147,86.8);
\node at (124,60) {Repeat each};
\node at (124,49) {site in $B$};
\draw[wire,->,line width=.85pt] (101,40.5)--(147,40.5);
\draw[lightline,line width=.55pt] (0,13)--(244,13);
\fill[blueq] (9,4) circle (2.45pt);
\node[anchor=west] at (16,4) {$\bar X$ support};
\draw[zmark] (79,4) circle (3.55pt);
\node[anchor=west] at (87,4) {$\bar Z$ support};
\draw[block] (143,-.55) rectangle (161,8.55);
\fill[wire] (147.5,4) circle (2.15pt);
\draw[wire!82,fill=white] (156.5,4) circle (2.15pt);
\node[anchor=west] at (165,4) {Repetition block};
\end{tikzpicture}%
\endgroup%
}
\caption{\textbf{Tuning recovery complexity.}
(a) The logical supports meet only at $i$. (b) Repetition blocks on $B$ (pairs shown) keep $n=d^2$ and $d_X=d_Z=d$ fixed as $F$ varies. The recovery cost scales as $\Theta(d\log_2 F)$.}
\label{fig:css-family}
\end{figure}

We tune the signal using a CSS code on $dF$ qubits, with $\log_2 F=\Theta(g(d))$. In Fig.~\ref{fig:css-family}(a), a phase flip at $i$ with probability $1/2$ cancels the mean sign of the blue $\bar X$ representative and all others that anticommute with $Z_i$. We choose the checks so that each remaining representative anticommutes with $Z$ on nearly half the sites in $B$, the complement of the blue row. The effects of $t-1$ independent phase flips at uniformly random sites in $B$ multiply, suppressing the signal to $F^{-\Omega(d)}$ and forcing a cost of $\Omega(d\log_2 F)$.

In Fig.~\ref{fig:css-family}(b), we reach $d^2$ qubits by encoding each site of $B$ in a repetition block. The blue row stays intact, and the circled $\bar Z$ representative uses just one qubit in each block it meets. Both distances remain $d$. Applying the same flips to one designated qubit per block preserves the signal bound. Conversely, undoing the repetition encoding leaves at most one error per faulty block, so Theorem~\ref{thm:rate} at length $dF$ gives a matching upper bound.
For growing $k$ below constant rate, we apply the same construction with constant inner distance to each qubit of a good outer CSS code. Every representative of a logical $X$ acts nontrivially on $\Omega(d)$ blocks, so independent phase errors in these blocks again suppress the signal exponentially. Appendices~\ref{app:hierarchy} and~\ref{app:growing} give the constructions.

\section{Recovery with bounded effective weights}
\label{sec:dimension}

So far, we have placed no restrictions on the effective weights of Pauli measurements or magic gates used in recovery.
For example, in the rotated surface code discussed in the last section, each row comparison involves a stabilizer of weight $2d$.
Applying a single-qubit $\mathrm T$ gate to an ancilla storing the corresponding parity likewise induces a phase that depends on all $2d$ input qubits.
Fault tolerance calls for limiting the spread of individual faults~\cite{Terhal2015,Bravyi2024,Liang2026Amplified}, which has motivated extensive work on low-weight stabilizer codes~\cite{BreuckmannEberhardt2021,Hastings2017WeightReduction,Wang2026CheckWeight,Wei2026LowWeight,Gu2026Planar}. This raises the question of how the number of input qubits each operation can probe affects the tradeoff.
On each branch, we propagate the measured Pauli or the rotation axis of a $\mathrm T$ or $\mathrm T^\dagger$ gate backward through preceding unitaries, omitting measurement projections.
The \emph{effective weight} of the operation is the number of input data qubits in the resulting support.

To see how bounding the effective weights affects the tradeoff, consider any branch that can occur without errors.
On this branch, measurements and magic gates together probe at most $w_M M+w_T T$ distinct input qubits.
To protect $k$ logical qubits, the probed region must support representatives of all $2k$ independent logical Pauli generators and hence contain at least $k$ qubits.
By the cleaning lemma~\cite{BravyiTerhal2009Cleaning}, exact recovery from up to $t$ errors requires the remaining qubits to support all these generators even after any $t$ sites are excluded.
This already gives $w_M M+w_T T\geq k+t=\Omega(d+k)$.
A finer count of the Pauli directions probed at each site, using the fact that every nontrivial logical Pauli has weight at least $d$, yields the following theorem, proved in Appendix~\ref{app:joint-clean}.

\begin{theorem}
\label{thm:weight}
Under the assumptions of Theorem~\ref{thm:tradeoff}, if measurements and magic gates have effective weights at most $w_M$ and $w_T$, respectively, then
\begin{equation}
 w_M M+w_T T\geq 2(k+d+t-1).
 \label{eq:weight-tradeoff}
\end{equation}
\end{theorem}

For constant $w_M$ and $w_T$, Eq.~\eqref{eq:weight-tradeoff} strengthens the universal lower bound on $M+T$ from $\Omega(d)$ to $\Omega(d+k)$.
Theorem~\ref{thm:tradeoff} guarantees a term linear in $k$ only when few measurements are used ($2^M<d$). Bounding both effective weights by constants thus makes this linear cost unavoidable, regardless of how the decoder combines measurements and magic gates.
As in Theorem~\ref{thm:hierarchy}, code structure can sharpen the parameter-based lower bound of Theorem~\ref{thm:weight}.
For the rotated surface code of odd distance $d$, we show in Appendix~\ref{app:patch} that a common effective weight cap $w$ gives $\min(M+T)=\Theta(d+d^2/w)$, which is quadratic in $d$ for constant $w$.
The minimum cost therefore scales linearly with $d$ if and only if $w=\Omega(d)$.

\section{Discussion}
This work reveals a fundamental tradeoff between Pauli measurements and magic gates in QEC.
The seemingly disparate concepts of QEC, measurement, and magic turn out to be linked by a single computational task, \textit{evaluating nonlinear Boolean functions}.
A decoder must evaluate such functions of the syndrome to determine the logical correction.
Pauli measurements allow a classical processor to perform this computation, while magic gates enable a quantum circuit to do so coherently, giving the decoder the flexibility to distribute the work between them.
We also identified the minimum combined cost $M+T$ as a code invariant and determined its range for given code parameters, suggesting that recovery complexity could serve as a criterion for quantum code design.
A particularly interesting message is that magic plays important roles even when the entire recovery can be implemented within the stabilizer formalism.
It would be valuable to explore this tradeoff under circuit-level noise with hardware-specific error rates and latencies to guide hybrid decoder design and optimize experimental implementations of QEC.

\begin{acknowledgments}
BG is funded by the BMFTR (PasQuops). ZWL is supported in part by NSFC under Grant No.~12475023 and startup funding from YMSC.
OpenAI's GPT-6.3 contributed substantially to the mathematical derivations and assisted with the writing.
The authors wrote most of the manuscript and verified all proofs in detail.
They take full responsibility for the manuscript and its results.
\end{acknowledgments}

\bibliography{references}

\appendix
\setcounter{secnumdepth}{2}

\section{The measurement--magic tradeoff}
\label{app:unified}

We follow Sec.~\ref{sec:distance}, starting with the correction rule and then asking how much of it a single branch of the decoder can implement. Combining the constraints on different branches gives Eq.~\eqref{eq:unified-tradeoff}. We then construct a family of codes showing that the measurement threshold in this bound is sharp.
Throughout this appendix, $t=\lfloor(d-1)/2\rfloor$, and we call the Pauli errors of weight at most $t$ correctable.

\subsection{Nonlinear correction and the degree of a single decision}
\label{app:decisions}

\begin{proof}[Proof of Observation~\ref{obs:affine}]
Propagating the output $Z$ backwards through the Clifford unitary gives a Pauli on the input and the fixed ancillas.
An $X$ or $Y$ on any computational-basis input bit would give expectation zero, inconsistent with a deterministic output.
The remaining $Z$ factors contribute $(-1)^{\bigoplus_{i\in S} x_i}$ for a fixed set $S$.
The ancillas and the overall Pauli sign supply a constant sign $(-1)^c$, so the output is $c\oplus\bigoplus_{i\in S}x_i$.
\end{proof}

We represent an $n$-qubit Pauli up to phase by its $X$ and $Z$ labels in $\mathbb F_2^{2n}$. Addition represents multiplication, and $[e,P]$ is one if $e$ and $P$ anticommute and zero otherwise. We write $e\perp V$ if $[e,P]=0$ for every $P\in V$. For a stabilizer space $\mathcal S$, the logical Paulis form the $2k$-dimensional space $\mathcal S^\perp/\mathcal S$ with its nondegenerate commutation pairing.

\begin{proof}[Proof of Observation~\ref{obs:nonlinear}]
A Clifford inverse encoder assigns each error $e$ a syndrome $\sigma(e)$ and a logical Pauli label $\lambda(e)$, both linear in $e$. If two correctable errors have the same syndrome, their product lies in $\mathcal S^\perp$ and has weight at most $2t<d$. It therefore belongs to $\mathcal S$, so $f(\sigma(e))=\lambda(e)$ defines the required correction on every allowed syndrome.

We will show that every nonzero linear combination of the $2k$ output bits has degree at least $t+1$, even if we assign arbitrary values to $f$ outside the allowed syndromes. This proves both the degree bound and independence, since an affine dependence would give a combination of degree at most one.
For $a\in\mathbb F_2^{2k}\setminus\{0\}$ the Boolean function
\begin{equation*}
 g_a(e)=a\cdot f(\sigma(e))\oplus a\cdot\lambda(e)
\end{equation*}
vanishes on all errors of weight at most $t$.
Since $a\ne0$, choose a logical Pauli $L$ with $a\cdot\lambda(L)=1$.
Then $g_a(L)=1$ because $\sigma(L)=0$ and $f(0)=0$.
Every binary label with at most $t$ ones has Pauli weight at most $t$.
In the multilinear polynomial for $g_a$ over $\mathbb F_2$, the coefficient of a monomial indexed by $I$ is the XOR of the values on all subsets of $I$.
Thus all coefficients of degree at most $t$ vanish, and $\deg g_a\ge t+1$.
For $t\ge1$, the linear term $a\cdot\lambda$ cannot supply this degree.
Since linear substitution cannot increase degree, $\deg(a\cdot f)\ge t+1$ for every extension of $f$.
At the full correction radius, $t+1=\lceil d/2\rceil$.
\end{proof}

\phantomsection\label{app:affine-tree}
To relate this degree to the circuit cost, let $U$ be the Clifford encoder. Up to a phase, a correctable error $E$ satisfies
\[
 U^\dagger E U (|0\rangle^{\otimes(n-k)}|\psi\rangle)
 =|s\rangle P_{f(s)}|\psi\rangle,
\]
where $s=\sigma(E)$. Let $|\Phi_k\rangle$ denote the state of $k$ Bell pairs shared by the logical register and an untouched reference. Encode $|s\rangle|\Phi_k\rangle$, apply recovery, and decode. This is equivalent to correcting $E$ on an encoding of $(P_{f(s)}^\dagger\otimes I)|\Phi_k\rangle$. Thus the output Bell label is exactly $f(s)$ on every branch of positive probability. This test recovers the correction bits even when the circuit never writes them into a register.

We can follow one such branch by testing at most one syndrome parity per counted operation. Start with the zero-syndrome state and a Pauli displacement $F(s)=X^s$ on the syndrome register. Conditional on earlier tests, the state is fixed and the displacement label is linear in $s$. A Clifford conjugates the displacement. Moving it through a rotation about $P$ reverses the angle precisely when $p(s)=[F(s),P]$ is one. At a measurement of $P$, choose an outcome $a$ of positive probability on the fixed state. The displaced state admits outcome $a\oplus p(s)$ because $\Pi_a F=F\Pi_{a\oplus[F,P]}$. Follow the feedback for that outcome.

At a leaf reached by an allowed syndrome, the displacement shifts a fixed Bell label linearly, so each correction bit is affine there. If the two continuations of a test $p$ have polynomial extensions $f_0$ and $f_1$, then $(1+p)f_0+p f_1$ extends their output at the parent. An empty branch can be assigned zero. Each test adds at most one to the degree, so $t+1\leq M+T+1$. To improve this to the distance term $2t$, we next track the logical observables that must be protected simultaneously.

\subsection{Distance and logical information on a single branch}
\label{app:history}

We now encode the logical halves of $|\Phi_k\rangle$ with zero syndrome and apply a physical error before recovery. This time the reference test requires the same decoded Bell state for every correctable error. Since the output marginal is pure, every branch of positive probability must return it. The same reasoning lets us fix any classical randomness and any pure components of stabilizer preparations in advance. We allocate all ancillas initially, absorb conditional preparations into Clifford gates, and keep discarded wires idle.

A branch is specified by its measurement history $b$. Supported terminal histories are prefix-free strings of at most $M$ bits, so there are at most $2^M$ of them. Let $\mathcal E_b$ contain the correctable errors that reach $b$ with positive probability, and put $s_b=\min_{e\in\mathcal E_b}\operatorname{wt}(e)$. These sets may overlap. Write $Y=M+T$ and $\Delta=Y-2t$.

\begin{lemma}[Cost of a history]
\label{lem:history}
For every supported history $b$ there are an integer $0\le u_b\le T$ and a space $U_b\subseteq\mathcal S^\perp$ with $U_b\cap\mathcal S=\{0\}$ such that
\begin{align}
 Y&\ge 2t-s_b+u_b,\label{eq:history-cost}\\
 \dim U_b&\ge 2k-u_b.\label{eq:history-rank}
\end{align}
For each $P\in U_b$ there is a fixed bit $c_b(P)$ satisfying
\begin{equation}
 [e,P]=c_b(P)\qquad(e\in\mathcal E_b).
 \label{eq:history-test}
\end{equation}
\end{lemma}

The two inequalities use the same $u_b$. Each logical representative $P$ differs from its canonical representative by a stabilizer, so Eq.~\eqref{eq:history-test} fixes a parity of the logical error bits up to an affine function of the syndrome. A magic gate that removes one such constraint is unavailable for the $2t-s_b$ term in Eq.~\eqref{eq:history-cost}.

\begin{proof}
Let $N$ count all qubits, including the reference $R$ and the workspace. The initial state has $N$ independent commuting Pauli stabilizers. An error $e$ changes only their signs. We track a subgroup whose binary sign exponents are affine functions of $e$ for all errors reaching the branch.

A Clifford conjugates the group. At a Pauli measurement keep the subgroup commuting with the measured operator and adjoin that operator with the observed sign. This cannot lower the dimension, since at most one generator is lost and in that case the new generator is independent. At a native rotation $\exp(\pm i\pi P/8)$ keep only the subgroup commuting with $P$~\cite{Beverland2020Lower}. Call the step a loss if this costs one dimension and let $u_b$ count these losses. Products of retained generators add their sign bits up to fixed Pauli phases. The final tracked space thus has dimension at least $N-u_b$.

The $2k$ output Bell stabilizers commute with this space because they share a joint eigenstate with it. The sum of their span and the tracked space has dimension at most $N$, so the intersection has dimension at least $2k-u_b$. Express a basis of the intersection as products of propagated rows. Trace the rows back to initial generators, assigning the identity as the origin of rows introduced by measurement. All physical operations leave $R$ untouched, so these products have the same reference labels at input and output. Independent Bell stabilizers have independent reference labels. On the initial encoded Bell state these labels specify independent logical classes on the data, up to input stabilizers. Indeed, after inverse encoding each Pauli on the reference is paired with the same logical Pauli up to transposition, while the syndrome and workspace factors are stabilizers. Their data representatives span $U_b$. Since their output signs are fixed, the initial commutation bits are determined as well, proving Eqs.~\eqref{eq:history-rank} and~\eqref{eq:history-test}.

To bound the cost of the remaining operations, choose $e\in\mathcal E_b$ of weight $s_b$ and compare its state to that for $e+g$. In the inverse encoding frame we can transfer the logical Pauli of $g$ to $R$ using $(P\otimes I)|\Phi_k\rangle=(I\otimes P^{\mathsf T})|\Phi_k\rangle$. Up to phase the two inputs are therefore related by $\lambda_R(g)D$, where $\lambda_R(g)$ denotes this reference Pauli and the label of $D$ is linear in $\sigma(g)$. Initially $D$ simply flips syndrome bits in that frame.

Propagate $D$ by Clifford conjugation, keeping $\lambda_R(g)$ on the left. At each loss choose a pre-rotation tracked generator $G$ anticommuting with $P$. Replace
\begin{equation*}
 D\longmapsto DG^{[D,P]} .
\end{equation*}
The new displacement commutes with $P$ and has the same action up to phase on the current state for $e$, which is an eigenstate of $G$. It may now act on $R$, but the circuit never does. Thus a loss requires no further condition on $g$.

At each other native gate and at every projection of axis $P$, record the bit $[D,P]$ and keep $D$ unchanged. These are mathematical tests, with no additional readouts. All updates are linear in $\sigma(g)$ with choices fixed by $b$, even if a test fails. Each test is therefore a commutator with an input stabilizer. Let $H\subseteq\mathcal S$ span these stabilizers. Then
\begin{equation}
 h=\dim H\le M+T-u_b .
 \label{eq:available-tests}
\end{equation}
If $g\perp H$, the displacement passes every remaining rotation and projector. In particular $e+g$ reaches $b$ with the same probability as $e$. On the output Bell pairs the sign changes are the logical commutation bits of $g$ plus linear functions of $\sigma(g)$ from the final $D$. Each such linear function amounts to multiplying a logical representative by a stabilizer. Exactness therefore gives a space $L$ of representatives of all $2k$ independent logical generators with
\begin{equation}
 g\perp H,\quad \operatorname{wt}(e+g)\le t
 \quad\Longrightarrow\quad g\perp L .
 \label{eq:history-local}
\end{equation}

We now use the correction radius to lower-bound $h$. Put $S=\operatorname{supp}(e)$, $s=|S|$, and $W=H+L$. Write $\pi_A$ for restriction of Pauli labels to sites in $A$. For any $J$ disjoint from $S$ with $|J|\le t-s$, every $g$ supported on $S\cup J$ satisfies the weight condition in Eq.~\eqref{eq:history-local}. Thus $\pi_{S\cup J}H$ and $\pi_{S\cup J}W$ have the same symplectic orthogonal complement on these sites. By nondegeneracy,
\begin{equation}
 \pi_{S\cup J}H=\pi_{S\cup J}W.
 \label{eq:history-projections}
\end{equation}
Moreover $\dim\pi_S H\ge s$. Otherwise the $s$ one-site factors of $e$ would give dependent lists of commutation bits against $H$. Removing the factors of a nonempty vanishing sum would produce a lighter error on the same history, contrary to minimality.

Shorten both $H$ and $W$ on $S$, that is, keep the rows vanishing there and delete those sites. Denote the resulting spaces by $H'$ and $W'$. Equation~\eqref{eq:history-projections} with $J=\varnothing$ lets us clear every row of $W$ on $S$ by adding a row of $H$. A cleared row represents zero in $W/H$ exactly when it belongs to the cleared part of $H$. Hence $W'/H'$ is isomorphic to $W/H$ and preserves its logical commutation form, since $H\perp W$ and the deleted coordinates vanish. Equation~\eqref{eq:history-projections} also gives $\pi_J H'=\pi_J W'$ for all $|J|\le t-s$ by matching the cleared row on $S\cup J$ before deletion.

Since $k\ge1$, some pair in $W'$ anticommutes. On some site its two local factors must anticommute, so $W'$ has local dimension two there. If $t-s>0$, so does $H'$. Shorten both spaces on this site as above. The logical pairing survives, the allowed size of $J$ decreases by one, and the dimension of the stabilizer space drops by two. Iterating for $t-s$ sites gives
\begin{equation*}
 h\ge s+2(t-s)=2t-s .
\end{equation*}
Combining this with Eq.~\eqref{eq:available-tests} proves Eq.~\eqref{eq:history-cost}.
\end{proof}

In particular, any history supported on the identity has $s_b=0$. Equation~\eqref{eq:history-cost} then gives $Y\ge2t$ for every measurement budget. To obtain the extra cost proportional to $k$, we must use the fact that the sets $\mathcal E_b$ cover all correctable errors.

\subsection{Proof of the piecewise bound}

Suppose too many independent constraints survive on each branch. We will construct one correctable error that violates at least one constraint on every branch it could reach. The two regimes with few measurements in Eq.~\eqref{eq:unified-tradeoff} correspond to using first one and then both binary Pauli coordinates at a site.

Let $N(a)$ count histories reached by at least one error of weight at most $a$, so $1\leq N(0)\leq N(a)\leq2^M$ for $0\leq a\leq t$. Order the histories by their minimum weights $s_i$. Lemma~\ref{lem:history} gives
\begin{equation}
 \dim U_i\ge 2k-\Delta-s_i .
 \label{eq:codim-history}
\end{equation}

\noindent\textit{First covering estimate, $2^M\leq t$.}---Choose the least positive $q$ with $N(q)\le q$, which exists since $N(2^M)\le 2^M$. For the first $m=N(q)$ histories we have $s_i\le i-1$. Indeed $N(0)\ge1$, and $N(i-1)>i-1$ for $2\le i\le m$ by minimality of $q$.

If $\Delta\le 2k-q$, history $i$ imposes at least $q-i+1$ independent affine equations by Eq.~\eqref{eq:codim-history}. Their independence as equations in $e$ follows from nondegeneracy of Pauli commutation. The union of the $m$ affine solution sets occupies a fraction at most
\begin{equation*}
 \sum_{i=1}^m 2^{-(q-i+1)}<1
\end{equation*}
of the full binary Pauli space. Choose a label outside this union and one equation it violates per history. Reversing the right-hand side of each selected equation gives a consistent linear system. Its right-hand side is a sum of at most $m$ independent columns of its matrix. Thus it has a solution supported on at most $m$ binary coordinates, and hence on at most $q$ sites. This error cannot reach any of the $N(q)$ histories, a contradiction. By integrality,
\begin{equation}
\Delta\ge 2k-q+1\ge 2k-2^M+1\quad(2^M\le t).
 \label{eq:one-per-site}
\end{equation}

\noindent\textit{Second covering estimate, $t<2^M<d$.}---We now need to violate up to two constraints per site. In this regime $2^M$ is even and at most $2t$ for both odd and even $d$. Choose the least positive $q$ with $N(q)\leq2q$, so $q\leq 2^{M-1}$. List the $N(q)$ histories reached by errors of weight at most $q$. Repeat entries if necessary to obtain $2q$ histories and sort them by minimum weight. For $1\leq a\leq q$,
\begin{equation*}
 s_{2a-1}\le a-1,\qquad s_{2a}\le a .
\end{equation*}
The first inequality uses $N(0)\ge1$ and $N(a-1)>2(a-1)$ for $a>1$. For the second, use $N(a)>2a$ if $a<q$, and $s_{2q}\le q$ otherwise.

Suppose $\Delta\le k-q$. Then $k\ge q$ and $\dim U_i\ge k+q-s_i$. We select a row from each of the $2q$ entries whose logical images together span a nondegenerate subspace. Process the pairs $(2a-1,2a)$ in decreasing order of $a$. After $j=q-a$ pairs, the span of the chosen images is nondegenerate of dimension $2j$. Project the two next logical spaces onto its symplectic orthogonal complement, of dimension $2(k-j)$. Each projection loses at most $2j$ dimensions, so the two resulting dimensions are at least $k-j+1$ and $k-j$, respectively. Their sum exceeds $2(k-j)$, hence the projected spaces cannot be orthogonal. Choose one vector from each with mutual commutation bit one. Their lifts enlarge the old span by the nondegenerate plane of their projections. This proves the induction, including when a history occurs more than once.

Let $A$ be the matrix of the chosen $2q$ physical representatives, one per row, and let $J$ swap the two binary coordinates at every site. All the rows commute with the same code stabilizers, so their physical commutators agree with their logical ones even across histories. Thus $AJA^{\mathsf T}$ is nonsingular. Cauchy--Binet over $\mathbb F_2$ gives
\begin{equation*}
 1=\det(AJA^{\mathsf T})=
 \sum_{|I|=2q}\det(A_I)\det(A_{J(I)}),
\end{equation*}
where $A_I$ restricts the columns to $I$. Terms for $I$ and $J(I)$ cancel in pairs unless $I=J(I)$. Some invertible minor must therefore consist of both coordinates of each of $q$ sites. The commutation bits against all chosen rows can be prescribed arbitrarily by a Pauli on those sites. Set bit $i$ to $1\oplus c_i(P_i)$ for the chosen row $P_i$. Again, an error of weight at most $q$ violates a constraint of every possible history. We conclude that
\begin{equation}
 \Delta\ge k-2^{M-1}+1\qquad(t<2^M<d).
 \label{eq:two-per-site}
\end{equation}

\noindent\textit{An arithmetic bound for one logical sign.}---The two covering estimates weaken as the number of histories grows. To obtain the constants in Eq.~\eqref{eq:unified-tradeoff}, we bound the cost of recovering a single logical sign.

\begin{lemma}
\label{lem:scalar}
Under the assumptions of Theorem~\ref{thm:tradeoff},
\begin{equation}
 M+\left\lfloor\frac{(T-1)_+}{2}\right\rfloor\geq B_t,
 \qquad B_t=2t-\operatorname{pop}(t),
\end{equation}
where $(x)_+=\max\{x,0\}$ and $\operatorname{pop}(t)$ counts the ones in the binary expansion of $t$.
\end{lemma}

\begin{proof}
Use the syndrome input of Appendix~\ref{app:decisions} and test $O=Z_{1,\mathrm{out}}Z_{1,R}$ after decoding. Let $\bar C$ represent the first logical $Z$ in this frame. For $s=\sigma(e)$ the output Bell label $f(s)$ fixes the test sign $y(s)=(-1)^{[e,\bar C]}$. The syndrome inputs have the same measurement probabilities as the corresponding corrupted encoded Bell states, since the logical Pauli can be moved to the untouched reference. Thus the same resource caps apply.

Write $\chi_a(s)=(-1)^{a\cdot s}$. We first show that any expansion
\begin{equation}
 2^h y(s)=\sum_a n_a\chi_a(s),\qquad n_a\in\mathbb Z,
 \label{eq:distance-characters}
\end{equation}
with a nonnegative integer $h$, valid on the allowed syndromes, requires $h\geq B_t$. We then construct such an expansion from the circuit.

Choose a logical Pauli $L=P_1\cdots P_w$ anticommuting with $\bar C$, with one single-site factor per occupied site. For $z_i\in\{1,-1\}$ put
\[
 W(z)=\sum_{i=1}^w z_i-w,\qquad
 F(z)=\prod_{j=0}^{t-1}(W(z)-4j).
\]
Using $z_i^2=1$, expand $F(z)=\sum_{|I|\leq t}h_I\prod_{i\in I}z_i$ with integer coefficients. All products $e_I=\prod_{i\in I}P_i$ in this expansion are correctable. Set $y_i=(-1)^{[P_i,\bar C]}$. Since $y(\sigma(e_I))=\prod_{i\in I}y_i$ and the characters also multiply, summing Eq.~\eqref{eq:distance-characters} with weights $h_I$ gives
\begin{equation}
 2^h F((y_i)_i)=\sum_a n_a F((\chi_a(\sigma(P_i)))_i).
 \label{eq:distance-witness}
\end{equation}

Since $L$ has zero syndrome, the signs for each character multiply to $+1$. Hence $W=4v$ for some integer $v$, and $F=4^t t!\binom{v}{t}$. Even for negative $v$ this binomial coefficient is an integer. Each term on the right of Eq.~\eqref{eq:distance-witness} is therefore divisible by $2^{2t+\nu_2(t!)}$, where $\nu_2$ counts factors of two.

The logical signs multiply to $-1$, so $W\equiv2\pmod4$. Each factor in $F$ now contributes exactly one factor of two. Comparing the two sides gives $h+t\geq 2t+\nu_2(t!)$. Using $\nu_2(t!)=t-\operatorname{pop}(t)$ yields $h\geq B_t$.

We next bound the denominator supplied by the circuit. Ordinarily, propagating a Pauli backwards through a native rotation can introduce a factor $1/\sqrt2$. Exactness lets us avoid this factor at the first rotation on each branch.

Fix a measurement prefix just before its first rotation $U=\exp(i\theta P)$, with $\theta=\pm\pi/8$. For every syndrome reaching this prefix, the normalized state $\rho_s$ is a pure stabilizer state. Its unsigned stabilizer group is common to the prefix, since the input states differ by Pauli displacements and Clifford gates and Pauli projections update the unsigned group independently of the signs. Thus $P$ either stabilizes these states up to sign or has zero expectation on all of them.

Let $A$ be the observable obtained by propagating $O$ backwards through the remaining circuit after $U$. Retain only histories possible for at least one allowed input. Their suffix operators satisfy $\sum_b K_b^\dagger K_b\leq I$, so $A=\sum_b K_b^\dagger O K_b$ is a Hermitian contraction. The conditional expectation on $U\rho_s U^\dagger$ must equal $y(s)$, since the unconditional expectation is already $\pm1$. Thus $A$ acts as $y(s)$ on the range of $U\rho_s$.

If $P$ stabilizes the state up to sign, the rotation has no effect. Otherwise replace $U\rho_s U^\dagger$ in this expectation by
\[
 J_s=(I+i\tan\theta\,P)\rho_s.
\]
Indeed, $\operatorname{Tr}J_s=1$ since $\operatorname{Tr}(P\rho_s)=0$, and $J_s$ has the same range as $U\rho_s$. It follows that $\operatorname{Tr}(AJ_s)=y(s)$. This substitution is linear and holds equally for unnormalized prefix states after multiplying by their probabilities. In the backward expansion the replacement sends $Q$ to $Q(I+i\tan\theta\,P)$, a linear combination of Paulis. Since $\tan\theta=\pm(\sqrt2-1)$, the replacement introduces only coefficients in $\mathbb Z[i,\sqrt2]$.

We can therefore expand the response along the supported histories without dividing by an outcome probability. Clifford gates permute signed Paulis. A projector $\Pi_\epsilon=(I+\epsilon P)/2$ sends $Q$ to $\Pi_\epsilon Q\Pi_\epsilon$, which is zero for anticommuting $P,Q$ and $(Q+\epsilon PQ)/2$ otherwise. Each later rotation contributes at most one factor $1/\sqrt2$. Histories with no rotation use only the first two rules. The input Pauli moments are zero or signed syndrome characters, so the expansion consists of terms
\[
 \frac{\alpha\,\chi_a(s)}{2^j(\sqrt2)^\ell},\qquad
 \alpha\in\mathbb Z[i,\sqrt2],\quad j\le M,\quad \ell\le (T-1)_+ .
\]

Since $y(s)$ is rational, we can take the rational component of each coefficient. Writing $\alpha=a_0+a_1\sqrt2+i(b_0+b_1\sqrt2)$ with integer coefficients, the rational component of $\alpha/(\sqrt2)^\ell$ is $a_0/2^u$ for $\ell=2u$ and $a_1/2^u$ for $\ell=2u+1$. This gives Eq.~\eqref{eq:distance-characters} with $h=M+\lfloor (T-1)_+/2\rfloor$, as required.
\end{proof}

\noindent\textit{Combining the bounds.}---If $M<B_t$, Lemma~\ref{lem:scalar} gives $T\geq2(B_t-M)+1$. For any power of two $a\leq t$ this implies
\begin{equation}
 \Delta\geq2(t-\operatorname{pop}(t))+1-M\geq2a-1-M,
 \label{eq:surplus}
\end{equation}
since $t-\operatorname{pop}(t)=\nu_2(t!)$ is nondecreasing and equals $a-1$ at $t=a$.

If $2^M\leq t$, then $M<2^M\leq t\leq B_t$. Averaging Eq.~\eqref{eq:one-per-site} with Eq.~\eqref{eq:surplus} at $a=2^M$ gives
\[
 \Delta\geq k+\tfrac12(2^M-M)\geq k.
\]

If $t<2^M<d$, then $2^{M-1}\leq t$. For $M=1$, Eq.~\eqref{eq:two-per-site} already gives $\Delta\geq k$. For $M\geq2$ we have $B_t\geq2^M-1>M$, since $B_t$ is nondecreasing. Averaging Eq.~\eqref{eq:two-per-site} with Eq.~\eqref{eq:surplus} at $a=2^{M-1}$ gives
\[
 \Delta\geq\tfrac12 k+\tfrac12(2^{M-1}-M)\geq\tfrac12 k.
\]
As $\Delta$ is integral, $\Delta\geq\lceil k/2\rceil$. Finally, for $2^M\geq d$, the error-free branch gives $\Delta\geq0$ by Eq.~\eqref{eq:history-cost}.

The second covering argument also proves the claim following Theorem~\ref{thm:tradeoff} about independent nonlinear decisions along a branch when $2^M<d$.
For a measurement prefix $b$, let $r_b$ be the rank of the $2k$ correction functions modulo affine functions on the compatible syndromes.
The $2k-r_b$ independent affine combinations give as many logically independent representatives with fixed signs on $b$, since syndrome parities can be absorbed into stabilizers.
For $1\le j\le M$, consider the prefixes after $j$ measurements, retaining earlier leaves. There are at most $2q=2^j$ such prefixes.
If every prefix had $r_b\le k-q$, each would supply at least $k+q$ such representatives.
Repeating prefixes to obtain $2q$ entries and selecting pairs and an invertible minor as above would then give an error of weight at most $q\le t$ excluded by every prefix, contradicting coverage.
Thus some prefix has $r_b\ge k-q+1$. Taking $j=\min\{M,\lfloor\log_2(k+1)\rfloor\}$ ensures $2q\le k+1$, so this branch retains more than $k/2$ independent nonlinear decisions at this stage.
For $M=0$, Observation~\ref{obs:nonlinear} gives $r_{\varnothing}=2k$ directly.
If $j=M$, the branch is terminal and $\dim U_b\le 2k-r_b$, so Eq.~\eqref{eq:history-rank} gives $T_b\ge u_b\ge r_b$, where $T_b$ counts magic gates on $b$.
If $j<M$, later measurements may reveal decisions already computed coherently. Here $k<2^M<d$, so the distance bound alone suffices. Counting only the operations on any completion $c$ in Eq.~\eqref{eq:available-tests} gives $T_c\ge 2t-s_c-M\ge t-M=\Omega(d)$.
In either case, at least one branch uses $\Omega(k)$ magic gates.

\subsection{Sharpness of the measurement threshold}
\label{app:threshold-example}

For $M<\lceil\log_2 d\rceil$, Theorem~\ref{thm:tradeoff} requires $T=\Omega(d+k)$.
We show that $M=\lceil\log_2 d\rceil$ measurements can suffice for exact recovery with $T=o(k)$.

\begin{lemma}
For every $d\geq3$ and $k\geq1$, there is a $\code{kd^2,k,d}$ code admitting exact recovery at $t=\lfloor(d-1)/2\rfloor$ with
\begin{equation}
 \begin{gathered}
 M=\lceil\log_2 d\rceil,\qquad T=O(d\ell),\\
 \ell=\left\lceil\log_2\sum_{a=0}^{\min(k,t)}\binom{k}{a}\right\rceil .
 \end{gathered}
\end{equation}
Only Clifford operations are needed after reading out a common index.
\end{lemma}

\begin{proof}

Take $k$ disjoint $d\times d$ blocks, with rows representing logical $Z$ and columns representing logical $X$. For odd $d$ we may use rotated surface codes. For even $d$ use generalized Shor blocks with adjacent $XX$ checks within each row and products of $Z$ strings on consecutive rows. These $d^2-1$ checks are independent and commute. A Pauli commuting with all checks has a constant $Z$ component along each row and the same $X$ parity on every row. Below weight $d$, the $Z$ component vanishes and all row parities are even, so the Pauli is a stabilizer. The row and column representatives anticommute at their intersection and have weight $d$.

For each $j=1,\ldots,d$, let $x_j,z_j\in\mathbb F_2^k$ list the sign flips of row $j$ and column $j$, respectively, across all blocks.
At most $t$ physical errors occur in total.
Each vector has weight at most $t$, and at most $t$ vectors of each type are nonzero.
Since $2t<d$, at least one index $j$ satisfies $x_j=z_j=0$.

Choose a binary $\ell\times k$ matrix $H$ whose kernel contains no nonzero vector of weight at most $t$.
A uniform random matrix maps each such vector to zero with probability $2^{-\ell}$, so a union bound proves existence.
Coherently extract $H(x_j+x_1)$ for all $j$ into ancillas using Clifford gates, since these are signs of products of stabilizers.
A strict majority of the vectors equal $Hx_1$, so bitwise majority followed by XOR gives every $Hx_j$.
Now $Hx_j=0$ exactly when $x_j=0$.
Repeat for columns and coherently select the smallest $j$ passing both tests.
The selected index $j$ depends only on the syndrome and specifies one common logical frame for all $k$ blocks.
Measure the $\lceil\log_2 d\rceil$ bits encoding $j-1$.

Use row $j$ and column $j$ as the logical frame of every block in a Clifford decoder.
Both signs are unchanged on each block, so the decoded logical Pauli is trivial, even on entangled inputs.
In any fixed decoding frame, changing representatives multiplies them by stabilizers, so within each class all $2k$ correction bits are affine in the syndrome.
Discard the syndrome and workspace and re-encode.

A reversible majority on $d$ bits uses $O(d)$ Toffolis.
Each full adder reduces three active bits of equal weight to a sum and a carry, leaving the inputs as garbage.
After $O(d)$ reductions, two binary numbers remain to be added and compared with the majority threshold.
The $2\ell$ majorities and all zero tests thus cost $O(d\ell)$ Toffolis, and a running OR identifies the first successful index with $O(d)$ more.
XORs encode the index in binary.
Each Toffoli has constant native $\mathrm T$ cost~\cite{Amy2013}.
\end{proof}

For $k=d^3$, we have $\ell=O(d\log d)$ and hence $T=O(d^2\log d)=o(k)$.
The decoder thus achieves sublinear magic cost at the first measurement budget for which $2^M\geq d$.

\section{Bounds and constructions for recovery complexity}

We first prove the universal bounds of Theorem~\ref{thm:rate} and give a decoder attaining the linear lower bound for the rotated surface code. We then derive a lower bound in terms of logical visibility and use it to prove both parts of Theorem~\ref{thm:hierarchy}.

\subsection{Universal bounds on recovery complexity}
\label{app:hash-invariant}

The minimum in Eq.~\eqref{eq:recovery-complexity} is a code invariant. Changing stabilizer generators or the logical basis leaves the physical recovery task unchanged. A local Clifford or qubit permutation preserves Pauli weight. Conjugating a decoder by this transformation in either direction preserves its cost.

\begin{proof}[Proof of Theorem~\ref{thm:rate}]
Let $t=\lfloor(d-1)/2\rfloor$.
For the lower bound, fix an exact decoder and a branch $b$ that occurs with positive probability on the error-free encoded Bell state.
Apply the argument of Appendix~\ref{app:history} with $e=0$. The spaces $H$ and $L$ in Eqs.~\eqref{eq:available-tests} and~\eqref{eq:history-local} give two linear maps on Pauli labels. Let $Q$ record commutation with a basis of $H$, and $v$ with a basis of $L$. Then $Q$ has $h\leq M+T$ rows and
\[
 \operatorname{wt}(g)\leq t,\quad Qg=0\quad\Longrightarrow\quad v(g)=0.
\]
The rows defining $v$ represent $2k$ independent logical Paulis, so $v$ has rank $2k$. Select $2k$ independent columns of $v$ among the single-site $X$ and $Z$ coordinates.

Set $a=\lfloor t/2\rfloor$. Distinct subsets of at most $a$ selected coordinates give distinct values of $Qg$. Otherwise their symmetric difference would define a Pauli of weight at most $2a\leq t$ with $Qg=0$ and $v(g)\ne0$. The same $Q$ is used for every subset, regardless of the branches the corresponding errors would actually follow. Thus every decoder satisfies
\begin{equation}
 M+T\geq h\geq\log_2\sum_{j=0}^{\min(a,2k)}\binom{2k}{j}.
 \label{eq:logical-count}
\end{equation}
Since $d\geq5$, we have $a=\Theta(d)$.
For $k\geq a$, the estimate $\binom{2k}{a}\geq(2k/a)^a$ in Eq.~\eqref{eq:logical-count} gives $M+T=\Omega(d\log_2(2+k/d))$.
For $k<a$, the logarithm is bounded and $M+T\geq2t$ by Theorem~\ref{thm:tradeoff}.
Minimizing over exact decoders gives the lower bound in Eq.~\eqref{eq:rate-range}.

For the upper bound, draw $m$ independent uniform elements of the stabilizer group $\mathcal S$, where
\begin{equation}
m=\left\lceil\log_2\sum_{j=0}^{2t}3^j\binom nj\right\rceil.
\label{eq:hash-upper}
\end{equation}
A Pauli with nonzero syndrome commutes with all these elements with probability $2^{-m}$.
There are fewer than $2^m$ such Paulis of weight at most $2t$, so some choice detects every one of them.
Two errors of weight at most $t$ yielding identical answers then have the same full syndrome.
A classical lookup and a Pauli correction suffice.
To estimate $m$, bound the sum in Eq.~\eqref{eq:hash-upper} by $3^{2t}\sum_{j=0}^{2t}\binom{n}{j}\leq(3en/(2t))^{2t}$. Since $t=\Theta(d)$ at the full correction radius, this gives $\mathcal R_t(\mathcal C)\leq m=O(d\log_2(2+n/d))$, completing Eq.~\eqref{eq:rate-range}.
\end{proof}

For $k=\Theta(n)$ the two logarithms in Eq.~\eqref{eq:rate-range} agree up to constant factors. For $n=d^2$ and $k=1$, the bounds instead allow costs from order $d$ to order $d\log d$. We now prove that these are the actual endpoints of the range.

\subsection{Recovery of the rotated surface code}
\label{app:surface}

\begin{figure}[!t]
  \centering
  \includegraphics[width=\columnwidth]{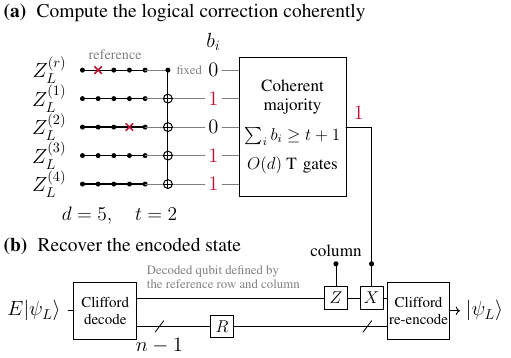}
  \caption{\textbf{Measurement-free recovery on a $\code{25,1,5}$ rotated surface code.} (a) Two physical $X$ errors (red crosses) produce relative-parity bits $(0,1,0,1,1)$. CNOT gates coherently extract the relative-parity bits $b_i$ of the stabilizer products $Z_L^{(i)}Z_L^{(r)}$. The circuit computes the row and column majority votes coherently using $O(d)$ $\mathrm{T}$ gates in total. In (b), their output bits control $X$ and $Z$ corrections on the decoded qubit, respectively. The Clifford decoder maps the reference row and column operators to this qubit's $Z$ and $X$ operators. $R$ unconditionally resets the remaining $n-1$ qubits in $|0\rangle^{\otimes(n-1)}$ for re-encoding.}
  \label{fig:rsc-majority}
\end{figure}

The rotated surface code attains the linear endpoint because its logical signs can be recovered by two majority votes. Figure~\ref{fig:rsc-majority} illustrates the coherent circuit for $d=5$.
For $d=2t+1$, let $P_1,\dots,P_d$ denote the disjoint row representatives of logical $Z$ with consistent signs.
The commutation bits $a_i=[E,P_i]$ satisfy $\sum_i a_i\leq t$.
The products $P_1P_i$ are stabilizers.
Their eigenvalue bits $b_i=a_1\oplus a_i$ agree with $a_1$ on at least $d-t=t+1$ rows, so their majority is $a_1$.
Since $b_1=0$, the vote for $d=3$ is $\operatorname{Maj}(0,b_2,b_3)=b_2\land b_3$, the rule in Fig.~\ref{fig:overview}(a).
Column representatives of logical $X$ give the second vote.
The two reference representatives anticommute and can be mapped by a Clifford decoder to the $Z$ and $X$ operators on the decoded qubit.
The row vote controls an $X$ and the column vote controls a $Z$ on that qubit.
These corrections cancel the logical Pauli up to phase.
Replacing the syndrome by fresh zero ancillas and re-encoding restores the original logical state and its reference.

Measuring all comparisons uses $2(d-1)$ readouts of weight $2d$. To interpolate between classical feedback and coherent recovery, first extract the comparison bits coherently with Clifford gates. A majority vote on $2t+1$ bits uses $A(t)=O(t)$ ANDs and affine operations~\cite{Chistopolskaya2018Granularity}. To see this, keep a bit $p$ and process each remaining pair $(a,b)$ by computing the carry $p\oplus[(p\oplus a)(p\oplus b)]$ and updating $p$ to $p\oplus a\oplus b$. The input sum equals the final $p$ plus twice the sum of the $t$ carries. For odd $t$ take a majority of the carries. For even $t$ include $p$ as a tie breaker. Thus $A(0)=0$ and $A(t)=t+A(\lfloor t/2\rfloor)$.

Each AND can be computed on a fresh target with four native $\mathrm T$ or $\mathrm T^\dagger$ gates~\cite{Gidney2018LogicalAND}. Alternatively, measure one input and copy the other to the target if the outcome is one. For each physical Pauli error, all comparison and arithmetic bits are definite and independent of the logical state, so the workspace may be discarded. Implementing $m$ of the $2A(t)$ ANDs by measurement gives $M=m$ and $T=4[2A(t)-m]$. Thus $M+T=O(d)$ throughout the tradeoff.

\subsection{Logical visibility and recovery complexity}
\label{app:visibility}

To move beyond this endpoint while keeping the parameters fixed, we need a lower bound sensitive to code structure. For a nonidentity logical Pauli $\bar P$, define its visibility by
\begin{equation}
V_t(\bar P)=\min_\mu\max_{S\in\mathcal S}
\left|\mathbb E_{E\sim\mu}(-1)^{[E,\bar P S]}\right|,
\end{equation}
where $\mu$ ranges over distributions on Pauli errors of weight at most $t$.
The same distribution must suppress the mean sign of every physical representative $\bar P S$. We claim that any exact recovery satisfies
\begin{equation}
M+T/2\geq\log_2(1/V_t(\bar P)).
\label{eq:visibility-bound}
\end{equation}

To see this, write $\Pi$ for the code projector and $\rho_\pm=2^{-k}\Pi(I\pm\bar P)$ for the normalized mixtures over the two logical eigenspaces.
Their half-difference is
\begin{equation}
\Xi=(\rho_+-\rho_-)/2=2^{-n}\sum_{S\in\mathcal S}\bar P S .
\end{equation}
Let $\mathcal N_\mu$ be the Pauli channel for a minimizing distribution.
By Pauli orthogonality, $\operatorname{Tr}[Q\mathcal N_\mu(\Xi)]$ vanishes outside the signed coset $\pm\bar P\mathcal S$, and its absolute value is at most $V_t(\bar P)$ within that coset.

Expand the recovered observable as $\mathcal D^\dagger(\bar P)=\sum_Q a_Q Q$ in the unnormalized Hermitian Pauli basis~\cite{Rall2019Pauli}. Here $\mathcal D$ is the recovery channel, with any branch impossible on all allowed inputs terminated at its first impossible outcome and assigned a maximally mixed output. Such branches contribute zero to this observable. On each supported history, Clifford gates permute signed Paulis, and stabilizer ancillas and discard cannot increase the sum of absolute coefficients. Each native rotation increases it by at most $\sqrt2$. A fixed measurement outcome sends $Q$ to zero or to $Q(I\pm P)/2$ for the measured Pauli $P$, with coefficient sum at most one. Summing over at most $2^M$ histories gives
\[
 1=\operatorname{Tr}[\bar P\mathcal D\mathcal N_\mu(\Xi)]
 \leq V_t(\bar P)\sum_Q|a_Q|\leq V_t(\bar P)2^{M+T/2},
\]
which proves Eq.~\eqref{eq:visibility-bound}.

\subsection{The full range for given parameters for one logical qubit}
\label{app:hierarchy}

We now construct the one-qubit family of Theorem~\ref{thm:hierarchy}. We first tune the visibility on a shorter code and then use repetition to fix the length without changing either logical distance. Given $1\leq g(d)\leq\log_2 d$, choose $F=\max\{1024,\lfloor 2^{g(d)}\rfloor\}$. For sufficiently large odd $d$, $1024\le F\le d$ and $\log_2 F=\Theta(g(d))$ uniformly. Set
\begin{equation}
N=dF,\quad m=\lceil2d\log_2 F\rceil,\quad
b=N-d,\quad \epsilon=2\sqrt{m/b}.
\end{equation}
Choose two weight-$d$ vectors $x,z\in\mathbb F_2^N$ whose supports meet at exactly one site $i$.
Let $B$ be the complement of the support of $x$, of size $b$.
In this construction $\perp$ denotes orthogonality under the binary dot product.

There exists an $m$-dimensional binary space $H\subset z^\perp$ for which $H^\perp$ contains no nonzero vector of weight below $d$, and
\begin{equation}
\left|b^{-1}\sum_{j\in B}(-1)^{h_j}\right|\leq\epsilon
\quad (0\ne h\in H).
\label{eq:balanced-restrictions}
\end{equation}
To prove existence, draw $m$ independent uniform rows from $z^\perp$.
Every nonzero vector of weight below $d$ lies outside $\operatorname{span}\{z\}$ and is orthogonal to all rows with probability $2^{-m}$.
A union bound gives failure probability at most $2^{-m}(eF)^d$.
Every nonempty sum of rows is uniform on $z^\perp$ and hence uniform on $B$, since the site $i$ outside $B$ can enforce orthogonality to $z$.
Hoeffding's inequality and a union bound over all nonempty sums give failure probability at most $2^{m+1}\exp(-b\epsilon^2/2)=2^{m+1}e^{-2m}$.
Their sum is less than one for sufficiently large $d$, since $2^{-m}(eF)^d\leq(e/F)^d$. As $\epsilon<1/2$, Eq.~\eqref{eq:balanced-restrictions} also rules out a vanishing nonempty sum of rows.

Set $W=H+\operatorname{span}\{x\}$.
The CSS code with $X$ checks $H$ and $Z$ checks $W^\perp$ encodes one qubit because $x\cdot z=1$.
Its pure logical $X$ representatives have labels $x+h$.
For $h\ne0$ their weight on $B$ alone exceeds $d$ by Eq.~\eqref{eq:balanced-restrictions}.
The pure logical $Z$ labels lie in $z+W^\perp\subset H^\perp$.
Thus both distances equal $d$, attained by $x$ and $z$ respectively.

To suppress all representatives under one distribution, apply $Z_i$ with probability $1/2$, then apply $Z$ at $t-1$ independent uniform sites drawn with replacement from $B$.
The resulting error has weight at most $t$.
Every representative $Q$ of logical $X$, including those dressed by $Z$ checks, has binary $X$ component $x+h$ for some $h\in H$.
Independence gives
\begin{equation}
\mathbb E(-1)^{[E,Q]}=
\frac{1+(-1)^{x_i+h_i}}{2}
\left(\frac1b\sum_{j\in B}(-1)^{h_j}\right)^{t-1}.
\end{equation}
The first factor vanishes for $h=0$.
For all remaining representatives the second factor has magnitude at most $\epsilon^{t-1}$.
Equation~\eqref{eq:visibility-bound} therefore yields
\begin{equation}
M+T/2\geq(t-1)\log_2(1/\epsilon)=\Omega(d\log_2 F),
\label{eq:hierarchy-lower}
\end{equation}
since $\log_2(1/\epsilon)=\tfrac12\log_2(b/m)-1=\Theta(\log_2 F)$ uniformly in the chosen range.

To obtain length $d^2$, leave the support of $x$ unchanged and replace each position in $B$ by a computational-basis repetition block, choosing positive lengths summing to $d^2-d$.
Let $D$ be the binary map repeating coordinates accordingly.
The new check spaces are $DH$ and $(DW)^\perp$, the latter including the within-block $ZZ$ checks.
The logical $X$ labels $D(x+h)$ cannot decrease in weight and $Dx$ still has weight $d$.
A logical $Z$ label $v$ satisfies $D^\top v\in z+W^\perp$.
Taking block parities cannot increase weight, and choosing one copy of each site of $z$ attains weight $d$.
Thus $d_X=d_Z=d$ still holds.

For the repeated code, draw sites uniformly from the original set $B$ and use one designated copy of each drawn site. This preserves all the signs above, so Eq.~\eqref{eq:hierarchy-lower} still holds. Conversely, undo the Clifford repetition encoders and discard the inner ancillas. Each affected block induces at most one error on the shorter code. Equation~\eqref{eq:hash-upper} at length $N=dF$ then gives a recovery cost of $O(d\log_2 F)$, followed by free re-encoding. Together these estimates prove Eq.~\eqref{eq:hierarchy} for $\code{d^2,1,d}$.

\subsection{Extension to growing logical registers}
\label{app:growing}

For the second part of Theorem~\ref{thm:hierarchy}, we use many blocks of constant inner distance. A nontrivial outer logical acts on a linear number of blocks, so even a constant number of random flips per block can suppress its visibility exponentially.

Take an asymptotically good binary CSS quantum low-density parity-check family~\cite{PanteleevKalachev2022}. A direct sum with a copy conjugated by Hadamards on every site equalizes the two CSS distances while preserving positive rate, linear distance, bounded check weights and bounded qubit degrees. Write the resulting parameters as $\code{N_0,K_0,D_0}$ with $K_0=\Theta(N_0)$ and $D_0\geq\delta N_0$ for a fixed $\delta>0$. Fix a sufficiently large odd integer $L>4/\delta$ and set $d=LD_0$. Then $t=\lfloor(d-1)/2\rfloor\geq2N_0$ for all sufficiently large $N_0$.

For $1\leq g(d)\leq\log_2 d$, set $F=\max\{1024,\lfloor 2^{g(d)}\rfloor\}$. Apply the construction of Appendix~\ref{app:hierarchy} with distance $L$ and initial length $LF$. The construction still works when $F>L$. With $m=\lceil 2L\log_2 F\rceil$, the two failure probabilities sum to at most $(e/F)^L+2^{m+1}e^{-2m}<1$ uniformly for $F\geq1024$. Since $F\leq d$ for sufficiently large $d$, repetition outside the support of $x$ gives a $\code{Ld,1,L}$ inner code with both distances equal to $L$.

Encode each outer qubit in one such block. A pure logical of either type induces a nontrivial outer logical of the same type, so it acts logically on at least $D_0$ blocks. Each such block contributes weight at least $L$, and lifting minimum representatives attains the product. Hence
\[
 n=N_0Ld,\qquad k=K_0,\qquad d_X=d_Z=LD_0=d,
\]
independently of $g$.

Apply the following noise independently in every block. Apply $Z$ at the distinguished site $i$ with probability $1/2$ and one further $Z$ on a designated copy of a uniformly chosen site in $B$. The total weight is at most $2N_0\leq t$. For any representative with a logical $X$ component in the block, the first random choice makes the mean sign vanish when $h=0$. Otherwise Eq.~\eqref{eq:balanced-restrictions} bounds its magnitude by
\[
 \epsilon=2\sqrt{\frac{m}{L(F-1)}} .
\]
Every representative of a fixed nontrivial pure outer logical $X$ has such a component on at least $D_0$ blocks, even after dressing by stabilizers. Independence gives $V_t(\bar X)\leq\epsilon^{D_0}$. Equation~\eqref{eq:visibility-bound} now yields
\[
 \mathcal R_t\geq D_0\log_2(1/\epsilon)=\Omega(d\log_2 F).
\]

Conversely, undo the repetitions in each block and discard the auxiliary qubits. The remaining code has length $N_0LF$ and distance $LD_0$, and the induced error has no greater weight. Equation~\eqref{eq:hash-upper} gives $O(d\log_2 F)$ measurements, followed by free re-encoding. Since $\log_2 F=\Theta(g(d))$, the recovery cost is $\Theta(d\,g(d))$ uniformly in $g$. All choices of $g$ share the same parameter sequence with $n=\Theta(d^2)$ and $k=\Theta(d)$, completing the proof of Theorem~\ref{thm:hierarchy}.

\section{Proof of the bounded-weight tradeoff}

In Sec.~\ref{sec:dimension}, the cost of each operation depends on which input qubits it probes. We first prove the universal weighted bound and then use the geometry of the rotated surface code to obtain a matching pair of bounds under a common weight cap.

\subsection{Local Pauli directions and logical representatives}
\label{app:joint-clean}

\begin{proof}[Proof of Theorem~\ref{thm:weight}]
Fix a branch $b$ of positive probability on the error-free encoded Bell state of Appendix~\ref{app:history}. Allocate all ancillas in advance, fix the adaptive choices on $b$, and retain discarded wires without acting on them. At each counted step $i$, let $P_i$ be the measured Pauli or the axis of a native rotation $\exp(\pm i\pi P_i/8)$. Write $V_i$ for the ordered product of all preceding unitaries, omitting projections, and define
\[
 Q_i=V_i^\dagger P_i V_i,\qquad A_i=\operatorname{supp}_{\rm data}(Q_i).
\]
Only the original data sites count. When $Q_i$ is a sum of Paulis, $A_i$ is the union of the data supports of its nonzero terms. With $M_b$ measurements and $T_b$ rotations on $b$, the total effective weight, counting repeated visits, obeys
\[
 W_b=\sum_{i\in b}|A_i|\leq w_M M_b+w_T T_b\leq w_M M+w_T T.
\]

Represent single-site Paulis modulo phase by $\mathbb F_2^2$ with its symplectic commutation form. Let $D_j$ be the span of the factors at site $j$ of all nonzero Pauli terms in all $Q_i$. Let $q$ and $\ell$ count the sites with $\dim D_j=2$ and $1$, respectively. We claim that
\begin{equation}
 r:=\sum_j\dim D_j=2q+\ell\leq W_b.
 \label{eq:joint-incidence}
\end{equation}
Indeed, write $V_i=C_i U_i$ with $C_i$ the product of preceding Cliffords alone. The unitary $U_i$ is a product of rotations about earlier pulled-back axes $Q_h$, since a Clifford multiplies $C_i$ on the left and $e^{\pm i\pi P_h/8}V_h=V_h e^{\pm i\pi Q_h/8}$. At the first step with $j\in A_i$, all these earlier rotations act trivially on $j$. Thus conjugating the Pauli $C_i^\dagger P_i C_i$ by $U_i$ leaves a single local factor at $j$ common to every term. A site with two independent directions must occur in at least two supports, proving Eq.~\eqref{eq:joint-incidence}.

We next show that the probed directions support representatives of every logical Pauli even after any $t$ sites are removed. A single-site Pauli $F_j\in D_j^\perp$ commutes with every $Q_i$. Its displacement $V_i F_j V_i^\dagger$ just before step $i$ therefore commutes with $P_i$ and passes unchanged through the projection or rotation. Only Clifford gates transform the displacement. For the branch operator $K_b$ and the product $C_b$ of its Clifford gates, including a final inverse encoding, we obtain
\[
 K_b F_j=(C_b F_j C_b^\dagger)K_b .
\]
The branch retains its positive probability. Since $t\geq1$, recovery corrects $F_j$ exactly. The propagated Pauli must act trivially on the decoded logical qubits to preserve their Bell state with the untouched reference. Multiplying the branch identities shows that any product of these single-site errors has the same property on $b$, regardless of its weight.

Let $\mathcal N=\mathcal S^\perp$ be the Pauli normalizer of the stabilizer space. For any set $J$ of at most $t$ sites, put $D_{\bar J}=\bigoplus_{j\notin J}D_j$, extended by zero on $J$. Suppose a nontrivial logical Pauli $L$ lies in $D_{\bar J}^\perp$. Its part outside $J$ is a product of the preceding invisible errors, so $b$ occurs with the original logical Bell state. Yet that product equals $L$ times the correctable error $L|_J$. Exactness on the logically transformed input requires a different Bell state on the same branch. This contradiction gives
\begin{equation}
 \mathcal N\cap D_{\bar J}^\perp\subseteq\mathcal S
 \quad\Longrightarrow\quad
 \mathcal N\subseteq\mathcal S+D_{\bar J},
 \label{eq:joint-clean}
\end{equation}
where we took symplectic orthogonal complements. Every logical class thus has a representative using only the probed directions and avoiding any prescribed $t$ sites~\cite{BravyiTerhal2009Cleaning}.

We first count the sites that contribute two independent directions. Choose two sets of at most $t$ rank-two sites each, covering $\min(q,2t)$ such sites in total. Use Eq.~\eqref{eq:joint-clean} to choose two representative bases of the same $2k$ logical generators, each avoiding its respective set. The matrix of commutation bits between the bases has rank $2k$, since multiplying by stabilizers preserves logical commutation. A rank-one site contributes zero because its local factors commute. Sites avoided by either basis also contribute zero. Each remaining site contributes rank at most two. Hence
\[
 2k\leq2\bigl(q-\min(q,2t)\bigr),\qquad q\geq k+2t.
\]
To obtain the full bound $r\geq 2(k+d+t-1)$, first suppose $q\geq t+d-1$. Choose representatives avoiding $t$ rank-two sites. Their span has dimension $2k$ and every nonzero element has weight at least $d$. Deleting a further $d-1$ rank-two sites preserves this dimension. The remaining local spaces therefore have total dimension $r-2(t+d-1)\geq2k$. This covers in particular $k\geq2$ and $t=1$, for which $d\leq4$ and $q\geq k+2$.

If there are too few rank-two sites for this deletion argument, we use the average weight of logical representatives. For $k=1$, avoid $t-1$ rank-two sites and average uniformly over all representatives of one fixed nontrivial logical class in the allowed spaces that vanish on those sites. The representatives form an affine space. Its projection on any remaining site contains zero by Eq.~\eqref{eq:joint-clean}, since that site can also be avoided. The marginal is thus uniform on a linear space of dimension at most $\dim D_j$. The probability of a nonidentity factor is at most $3/4$ on a rank-two site and $1/2$ on a rank-one site. Every representative has weight at least $d$, so
\begin{align*}
 d&\leq\tfrac34(q-t+1)+\tfrac12\ell,\\
 r&\geq 2d+\tfrac12 q+\tfrac32(t-1)\geq 2d+\tfrac52 t-1.
\end{align*}
Since $t\geq1$ and $r$ is integral, $r\geq2d+2t$.

For $k,t\geq2$, take a basis avoiding $t$ rank-two sites. In its span impose zero on another $k-2$ rank-two sites. These conditions cost at most $2(k-2)$ dimensions, leaving at least four. Average over a four-dimensional subspace. Fifteen of its sixteen elements have weight at least $d$. Applying the same local probability bounds and using $q\geq k+2t$ gives
\begin{align*}
 \tfrac{15}{16}d&\leq\tfrac34(q-t-k+2)+\tfrac12\ell,\\
 r&\geq\tfrac{15}{8}d+2k+\tfrac52 t-3.
\end{align*}
The last expression exceeds $2(k+d+t-1)-1$ because $d\leq2t+2<4t$. Integrality gives $r\geq2(k+d+t-1)$ in all cases. Combining this with Eq.~\eqref{eq:joint-incidence} proves Eq.~\eqref{eq:weight-tradeoff}.
\end{proof}

\subsection{Rotated surface codes under a common weight bound}
\label{app:patch}
Consider a rotated surface code of odd distance $d=2t+1$ and suppose $w_M=w_T=w$ with $1\leq w\leq d^2$. Let $A_{\rm joint}$ be the union of the supports of all counted operations on the error-free branch $b$. Equation~\eqref{eq:joint-clean} implies that every nontrivial logical representative meets $A_{\rm joint}$ in at least $t+1$ sites. Otherwise removing those sites would leave no representative of an anticommuting logical Pauli in the remaining directions. The $d$ disjoint logical columns therefore require $w(M+T)\geq d(t+1)$.

For the upper bound, use the $2(d-1)$ row and column comparisons of Appendix~\ref{app:surface}. Split each weight-$2d$ comparison into $q=\lceil 2d/w\rceil$ disjoint factors $P_j$ of weight at most $w$. To read only their product, prepare a cat state $(|0^q\rangle+|1^q\rangle)/\sqrt2$, apply $P_j$ controlled by its $j$th qubit and measure the controls in the $X$ basis. The data operator for outcome $y$ is
\[
 2^{-(q+1)/2}\left(I+(-1)^{|y|}\prod_jP_j\right),
\]
so the outcome reveals only the comparison sign.

Prepare all cat states before coupling them to the data and use each control once. Pulling an $X$ readout backwards attaches its own factor $P_j$. Earlier controlled Paulis can add $Z$ factors on their controls without enlarging the data support. Evaluating both votes classically therefore uses at most $2(d-1)\lceil 2d/w\rceil$ counted operations. The column bound and $M+T\geq2t$ from Theorem~\ref{thm:tradeoff} give the matching lower bound, so the minimum combined cost is $\Theta(d+d^2/w)$ uniformly for $1\leq w\leq d^2$.

\end{document}